\pdfoutput=1
\documentclass[10pt]{article}
\usepackage{rendermark}

\DeclareMathOperator{\tr}{tr}
\DeclareMathOperator{\clip}{clip}

\DeclareMathOperator{\TV}{TV}
\DeclareMathOperator{\Raster}{Raster}

\DeclareMathOperator{\atantwo}{atan2}
\newcommand{\E}{\mathbb{E}}
\newcommand{\Pp}{\mathbb{P}}
\newcommand{\R}{\mathbb{R}}
\newcommand{\norm}[1]{\lVert #1\rVert}

\newcommand{\rmark}{RenderMark}
\newcommand{\rmg}{RM-Global}
\newcommand{\SX}{S_X}

\hypersetup{
  pdftitle={RenderMark: Watermarking Provenance from LLM-Generated Code to Video},
  pdfauthor={Zhenyu Liu, Zheng Gao, Xiaoyu Li, Feng Xu, Xun Li, Jiaojiao Jiang, Yulei Sui, Zhenchang Xing}
}

\title{RenderMark: Watermarking Provenance from\\ LLM-Generated Code to Video}
\author{%
  \textbf{Zhenyu Liu}$^{1,*}$\quad
  \textbf{Zheng Gao}$^{1,*}$\quad
  \textbf{Xiaoyu Li}$^{1}$\quad
  \textbf{Feng Xu}$^{1,2}$\\[1.5pt]
  \textbf{Xun Li}$^{2}$\quad
  \textbf{Jiaojiao Jiang}$^{1}$\quad
  \textbf{Yulei Sui}$^{1}$\quad
  \textbf{Zhenchang Xing}$^{2}$\\[3.5pt]
  {\small $^{1}$University of New South Wales \qquad $^{2}$CSIRO \qquad \textit{$^{*}$Equal contribution}}\\[2.5pt]
  {\footnotesize\texttt{\{zheng.gao1, xiaoyu.li2, feng.xu2, jiaojiao.jiang, y.sui\}@unsw.edu.au}}\\[1pt]
  {\footnotesize\texttt{zhenyu.liu4@student.unsw.edu.au}\qquad\texttt{\{Xun.Li, Zhenchang.Xing\}@csiro.au}}%
}
\shorttitle{Watermarking Provenance from LLM-Generated Code to Video}

\begin{document}
\thispagestyle{fancy}\enlargethispage{20pt}
\maketitle
\begin{abstract}
Large language models increasingly produce explainer videos and animated charts by writing programs that a renderer executes. After rendering, only the video circulates, so a watermark in the source code that leaves the frames unchanged cannot be checked. Post-hoc pixel watermarks remain applicable, but they add spatial residuals to the flat fills and sharp edges that dominate this content, and in our tests one pass of super-resolution erases nearly all of them. To address this, we propose \rmark, a training-free framework that embeds a keyed 32-bit identifier during rendering. \rmark{} uses the renderer's knowledge of object identity to assign foreground objects to two groups of similar area, and shifts the paint colors of the two groups in opposite directions over time without repainting the backdrop. A blind split-pilot detector finds both groups and decodes the identifier from the video and the key alone. We theoretically analyze when the opposed contrast survives region-level distortion and temporal filtering, show that held-out pilot scores have zero mean under wrong keys at every fixed phase, and derive how many null draws suffice for a speed search. On 30 HTML and Manim scenes under 11 attacks, \rmark{} verifies 291 of 330 attacked clips, against 226 for the strongest post-hoc baseline, and adds no measured variance to flat regions in 24 of 29 scenes. On ten further scenes from Blender, Three.js, and Manim, it verifies 77 of 80 transformed clips. Overall, \rmark{} offers practical provenance for code-rendered video, and the analysis explains where it fails.

\rmlinks{https://github.com/Reckl4ss/RenderMark}{github.com/Reckl4ss/RenderMark}{https://reckl4ss.github.io/rendermark-page/}{reckl4ss.github.io/rendermark-page}
\end{abstract}

{\setlength{\intextsep}{6pt}
\begin{figure}[h!]
  \centering
  \includegraphics[width=\linewidth]{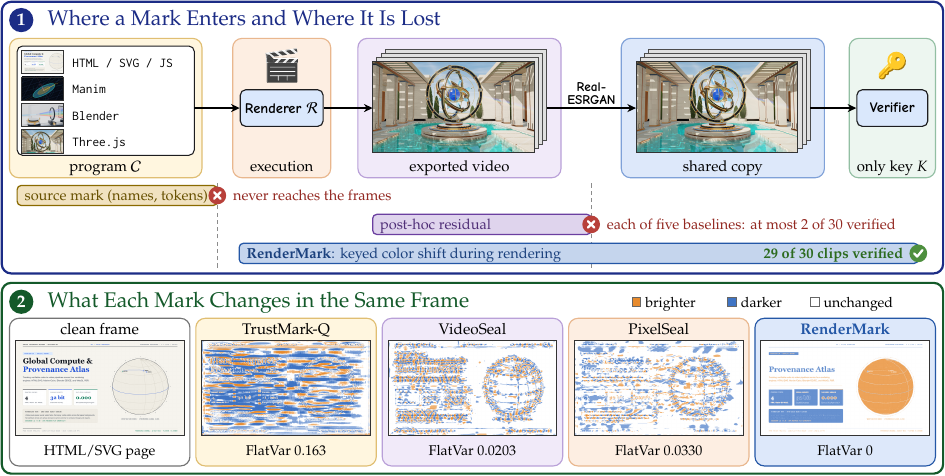}
  \captionsetup{skip=4pt}
  \caption{\textbf{Where a watermark enters a code-rendered video, and what it changes.} Top: a self-made Three.js scene on its way from source code to a shared copy, with counts from our 30-scene benchmark. A mark in names or tokens never reaches the frames, and a residual on finished frames rarely survives Real-ESRGAN, whereas the color shift that \rmark{} adds during rendering usually does. Bottom: luminance change in one frame of an HTML/SVG page, with full color at 1.5 code values. Single-frame FlatVar uses the $19\times19$ constant-color criterion of \cref{tab:quality} on this frame alone, and lower is better.}
  \label{fig:overview}
\end{figure}}

\clearpage
\rmcontents
\clearpage

\section{Introduction}
\label{sec:intro}

A growing share of synthetic video is written rather than sampled. Coding agents now turn a prompt into an HTML, SVG, or Manim program or a scripted 3D scene, and a renderer executes it to produce explainer videos, animated charts, and mathematical animations~\citep{chen2026code2video,ku2025theoremexplainagent,li2025opusanimation}. Recent benchmarks evaluate this route as a video generation paradigm in its own right~\citep{diao2026vibevideobench,kwan2026reelcodebench}. As such videos spread, a platform needs to determine whether a given clip was exported by its own service, and which export it was. Watermarking is well suited to this task because it places an active signal in the content itself, so the evidence persists even when metadata is stripped or rewritten.

Existing watermarks attach to other stages of the pipeline. Token-level schemes mark the text or code that a language model emits~\citep{kirchenbauer2023watermark,dathathri2024synthidtext,lee2024sweet,gao2026entropy,li2026zkbind}, and in-generation schemes modify the noise or the weights of a diffusion model~\citep{wen2023treering,yang2024gaussianshading,fernandez2023stablesignature,hu2025videoshield,gao2026slice}. While these methods are effective where they apply, neither reaches a code-rendered video. A token watermark lives in a source string that is discarded after execution: two programs that differ only in variable names, comments, or sampled tokens can render to identical frames, and no detector that sees the frames can tell them apart. A latent watermark needs an initial noise tensor, and a browser or a Cairo canvas has none. A recent research agenda draws the same line between direct generation and code rendering~\citep{gao2026rethinking}, on a conceptual level and without experiments.

Post-hoc pixel watermarks offer a more general alternative because they act on finished frames~\citep{zhang2019rivagan,fernandez2024videoseal,soucek2025pixelseal,bui2025trustmark}. However, their spatial residuals are designed for textured natural footage, whereas code-rendered video consists mostly of constant fills, sharp type, and still backdrops. On such surfaces a residual has nowhere to hide and appears as mottling, grain, or halos around edges (\cref{fig:purity}). The same surfaces also make removal easy, since a restoration model that expects flat regions to be flat will smooth the residual away. In our tests, one pass of a public super-resolution model~\citep{wang2021realesrgan} leaves at most 2 of 30 clips verifiable for each of the five post-hoc baselines.

Our key observation is that the renderer knows two things that a finished frame no longer shows: which pixels belong to the same object, and which instant of the animation is being drawn. A color offset applied to a whole object is constant across its interior, so it adds no texture. If one group of objects moves up in color while another group of similar area moves down by the same amount, the frame average barely changes, yet the difference between the groups persists under any process that preserves object colors. Opposed luminance changes in two image areas have been used against de-flickering before~\citep{vanleest2010patent}, and marks have been added at compositing time~\citep{li2015hilight,sinclair2018patent}. What has been missing for code-rendered video is a way to assign the two signs to foreground objects by identity, and a detector that recovers which pixels carried which sign after the objects, the source, and the masks are gone.

Motivated by this observation, we propose \rmark, a training-free watermarking framework for code-rendered video. At render time, \rmark{} assigns foreground objects to two groups, balances their areas, and shifts their paint colors by a keyed periodic packet with opposite signs, without repainting the backdrop. When a scene has too little foreground, a router falls back to a uniform frame-wide offset. At verification time, the detector sees only the suspect video and the key. It reduces the video to color traces of small flat regions, fits the unknown signs of these regions on one half of the known pilot symbols, and tests the fit on the other half. The best phase, and optionally the best playback speed, is then used to decode a 32-bit identifier, and a rank test against wrong keys calibrates the decision.

We summarize our contributions as follows:
(i) We formalize the provenance gap opened by code-driven video generation. A source-level mark that leaves the frames unchanged cannot be detected after execution (\cref{prop:gap}), and post-hoc residuals disturb the flat regions that dominate rendered graphics.
(ii) We propose \rmark, which, to our knowledge, is the first watermark that assigns opposed color offsets to foreground objects by identity inside HTML/SVG and Manim renderers and recovers a multi-bit payload blindly from the exported video.
(iii) We analyze the scheme theoretically: sufficient conditions under which the opposed contrast and the payload survive (\cref{thm:contrast,thm:survival}), the exact response of each symbol to temporal filters (\cref{prop:filter}), a zero mean and a sub-Gaussian tail for held-out pilot scores under wrong keys at each fixed phase (\cref{thm:heldout}), and a number of null draws that suffices for a speed search (\cref{thm:rank}).
(iv) We evaluate \rmark{} on 30 scenes from two renderers against five post-hoc baselines with matched 32-bit payloads, covering 2{,}310 attacked clips and four playback speeds. We add ten self-made scenes from Blender, Three.js, and Manim at 1080p, and we relate the observed failures to the analysis.

\section{Related Work}
\label{sec:related}

\subsection{Code-Driven Video and Source-Level Watermarks}
Language models have moved from describing visuals to programming them. Code2Video~\citep{chen2026code2video} and TheoremExplainAgent~\citep{ku2025theoremexplainagent} write Manim scenes for teaching, OpusAnimation~\citep{li2025opusanimation} studies animated charts, and VibeVideoBench~\citep{diao2026vibevideobench} and ReelCodeBench~\citep{kwan2026reelcodebench} evaluate agents that build or rebuild whole videos as programs. For provenance, the closest text-domain tools are token watermarks, which bias sampling toward keyed subsets of the vocabulary~\citep{kirchenbauer2023watermark,dathathri2024synthidtext}, with variants for the low-entropy setting of source code~\citep{lee2024sweet}. Later work studies how post-training shrinks the entropy that such marks rely on~\citep{gao2026entropy}, how a detector can be audited in zero knowledge~\citep{li2026zkbind}, and how many tokens attribution and payload extraction require~\citep{li2026forensics}. Agent watermarks mark the sequence of actions instead of the text~\citep{gao2026trace,zeng2026trajmark}. All of these methods verify a string or a log. Once the program has been executed and only the video circulates, there is nothing left to test. A recent agenda organizes image, video, source-code, and rendering-aware watermarks by production stage~\citep{gao2026rethinking}. It is conceptual, whereas we build and evaluate a method for the rendering stage. Watermarks for vector graphics perturb the geometry of curves~\citep{doncel2007vector}. Some of them can be read from a raster image of the drawing~\citep{rasmussen2020deepmorph}, but they carry the message in the shape of the paths, which an animation changes from frame to frame.

\subsection{Image and Video Watermarking}
Classical schemes spread a keyed signal over transform coefficients~\citep{cox1997spread}, and learned encoders such as HiDDeN~\citep{zhu2018hidden} and StegaStamp~\citep{tancik2020stegastamp} replaced the hand-designed transform by a network trained against distortions. For video, RivaGAN~\citep{zhang2019rivagan}, VideoSeal~\citep{fernandez2024videoseal}, and PixelSeal~\citep{soucek2025pixelseal} embed multi-bit messages into finished frames, while TrustMark~\citep{bui2025trustmark} and VINE~\citep{lu2025vine} target images at arbitrary resolution and under generative editing. LAVA~\citep{zeng2026lava} fuses semi-fragile audio and visual marks to localize tampering in short videos. A second family acts inside the generator, either through the initial noise~\citep{wen2023treering,yang2024gaussianshading,hu2025videoshield,zhu2026sigmark,li2026videomark} or through the decoder weights~\citep{fernandez2023stablesignature}. SLICE~\citep{gao2026slice} divides the initial noise among four semantic factors, so that a local edit can be traced to one of them. These approaches need a stochastic latent or a trainable decoder, and a deterministic renderer provides neither. \rmark{} shares the motivation of the second family, since it also embeds before the content is finished, but it uses object identity in place of latent noise.

\subsection{Temporal and Render-Time Marking}
The components closest to ours come from older work on temporal carriers. Haitsma and Kalker~\citep{haitsma2001cinema} modulate the mean luminance of cinema frames over time, and a patent by van Leest and Linnartz~\citep{vanleest2010patent} raises the luminance in one image area while lowering it in another so that the mark survives de-flickering. Patchwork~\citep{bender1996techniques} is an early spatial scheme built on opposed brightness changes. Screen-to-camera systems hide data in complementary frames or small lightness changes~\citep{wang2014inframe,nguyen2016texturecode,zhang2018chromacode}, HiLight~\citep{li2015hilight} drives pixel translucency through the alpha channel, and two patents describe marks added by a style sheet or by artwork layers~\citep{sinclair2018patent,kamath2022patent}. Learned schemes also cover screen content~\citep{liang2025screenmark} and marks on 3D assets that are read from rendered views~\citep{yoo2022deep3d}. We do not claim opposed offsets or render-time embedding as such. Our contribution is to attach the offsets to foreground objects by identity in a code renderer, to recover the unknown spatial signs blindly by split-pilot fitting, and to analyze and evaluate the resulting scheme on code-rendered video.

\subsection{Watermark Removal}
Regeneration attacks pass content through an autoencoder or a diffusion model, and invisible image marks have been shown to be provably removable in this way~\citep{zhao2024provably}. Controllable regeneration from clean noise extends the attack to higher-amplitude marks~\citep{liu2025ctrlregen}. Marks in the diffusion trajectory can be removed by partial noising and stochastic resampling~\citep{bao2026shift,bao2026drift}, and marks bound to image semantics by edits that a language model guides~\citep{gao2026csi}. \rmark{} uses neither carrier, and we did not test these image attacks on video. Other attacks use learned compression~\citep{balle2018variational,begaint2020compressai}, spectral optimization~\citep{kassis2025unmarker}, collaborative denoising~\citep{dabov2007bm3d}, and blind super-resolution~\citep{wang2021realesrgan}. WAVES~\citep{an2024waves} and VideoMarkBench~\citep{jiang2025videomarkbench} organize such attacks into benchmarks. Most of these operators act on each frame and aim to keep object colors intact, which is the property that our analysis in \cref{sec:theory} relies on. Operators that act along time are a different matter, and we treat them separately.

\section{Method}
\label{sec:method}

\begin{figure}[t]
  \centering
  \includegraphics[width=\linewidth]{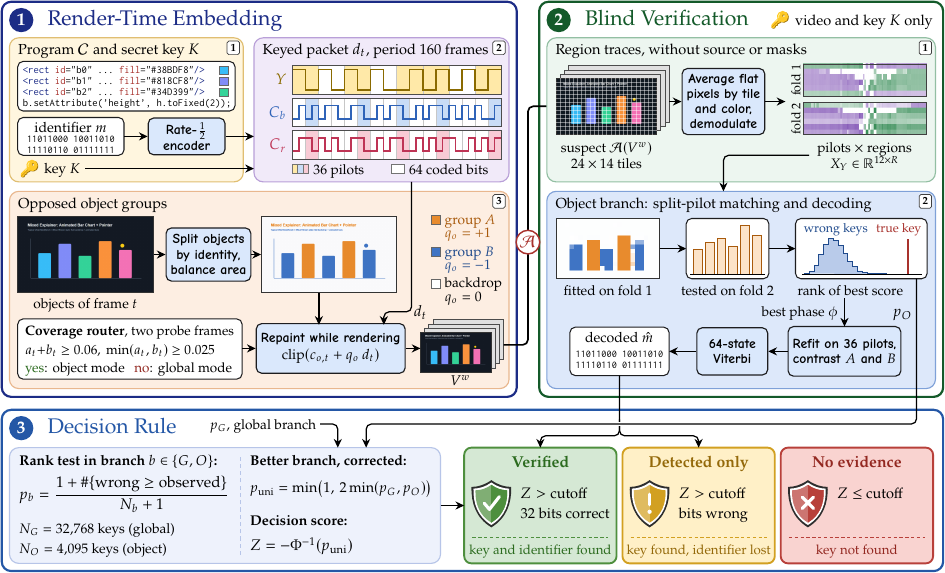}
  \caption{\textbf{The \rmark{} framework.} Pictures, curves, and bits come from the released demo scene. Panel 2 uses the clip after H.264 at CRF 28. (1) The key and the encoded identifier define a periodic packet, shown for its first 64 frames with shaded pilot slots. During rendering, the paint of the two object groups moves by $+d_t$ and $-d_t$. The router applies one mode to the whole clip, and global mode shifts the full frame instead. (2) The verifier sees only the transformed video and the key. Flat pixels are averaged by tile and color and demodulated into a pilot matrix with one column per region, drawn for the 93 of 422 regions with the largest weights. Green entries are positive and purple entries are negative. A pattern fitted on one fold of the luminance pilots is tested on the other fold, and the best score over all phases is ranked among wrong keys, here 4{,}000. The payload is decoded at the best phase. The global branch correlates the frame mean with the pilots and is not drawn. (3) The two ranks give the score $Z$ and the outcome.}
  \label{fig:pipeline}
\end{figure}

In this section, we introduce \rmark, illustrated in \cref{fig:overview,fig:pipeline}. At a high level, \rmark{} writes a keyed periodic color signal into the paint of foreground objects while the program is being rendered, with opposite signs on two groups of objects. At verification time, the detector rebuilds this signal from the exported video alone. We first define the setting, then describe the packet, the object groups, the blind detector, and the calibration of its scores.

\subsection{Render-Time Formulation}
\label{sec:formulation}
Let $\mathcal{C}$ be an executable program, $K$ a secret key, and $m\in\{0,1\}^{32}$ an identifier of the export. A trusted server runs the marked renderer and publishes the video $V^{w}=\mathcal{R}(\mathcal{C},K,m)$. The video then passes through an unknown transformation $\mathcal{A}$, such as transcoding, cropping, restoration, or a change of playback speed. A verifier that holds only $\mathcal{A}(V^{w})$ and $K$ outputs a score and an estimate $\hat m$. It has no access to $\mathcal{C}$, to the clean video, or to any mask.

A renderer paints each object $o$ with a color $c_{o,t}\in\R^3$ at frame $t$. \rmark{} changes this color and nothing else:
\begin{equation}
  V^{w}_t=\Raster\!\Bigl(\mathcal{C},\;t,\;\bigl\{\clip\bigl(c_{o,t}+q_o\,d_t\bigr)\bigr\}_{o}\Bigr),
  \qquad q_o\in\{-1,0,+1\},
  \label{eq:render}
\end{equation}
where $d_t\in\R^3$ is the keyed offset at frame $t$, $\clip$ limits each channel to $[0,255]$, and $q_o$ is the group sign of object $o$. Objects with $q_o=+1$ form group $A$, objects with $q_o=-1$ form group $B$, and $q_o=0$ marks everything that must not change, in particular the backdrop. Geometry and layout are left as the program defines them, and so is the timing of the animation, except in the fallback mode of \cref{sec:routing}.

\subsection{Cyclic Packet and Payload Code}
\label{sec:packet}
A clip may be cut at any point, so the offset repeats with a period of $P=160$ frames, which is 5.33 seconds at 30 frames per second. Let $u=t\bmod P$ and let $a\in\{Y,C_b,C_r\}$ index the axes of the BT.601 color transform $B$. Axis $a$ is divided into slots of $2w_a$ frames, and slot $j$ carries one symbol $s_{a,j}\in\{-1,+1\}$ as a square wave:
\begin{equation}
  d_t=B^{-1}\Bigl[\,\beta_a\; s_{a,\lfloor u/(2w_a)\rfloor}\;(-1)^{\lfloor u/w_a\rfloor}\Bigr]_{a\in\{Y,C_b,C_r\}},
  \qquad (w_Y,w_{C_b},w_{C_r})=(4,2,2).
  \label{eq:packet}
\end{equation}
Every slot therefore spends half of its frames above and half below the original color and sums to zero over time. A luminance slot lasts 8 frames and a chrominance slot 4 frames, which corresponds to 3.75 and 7.5 slots per second. The faster rate is placed on chrominance because the eye is less sensitive to fast chromatic change. In object mode the amplitudes are $\beta_Y=1.00$ and $\beta_{C}=0.65$ code values, about the size of one quantization step.

One period holds $20+40+40=100$ slots. Of these, 36 carry pilot symbols, 12 on each axis at fixed positions with keyed signs, and 64 carry the coded identifier, 8 on $Y$ and 28 on each chrominance axis. Pilot signs come from a pseudorandom generator seeded with a SHA-256 hash of the key, and the two chrominance pilot sequences are orthogonal by construction. The 32 identifier bits are encoded by a rate-$1/2$ tail-biting convolutional code~\citep{ma1986tbcc} with constraint length 7 and generators $(133,171)$ in octal. Its minimum distance at this length is $d_{\min}=10$, which we verified by an exact trellis search. A keyed permutation and sign mask derived with HMAC-SHA256 are applied before transmission.

\subsection{Opposed Object Groups and Routing}
\label{sec:routing}
Both renderers expose their objects. For HTML and SVG, \rmark{} edits the \texttt{fill}, \texttt{stroke}, and \texttt{background-color} of page elements. For Manim, it shifts the paint of each vector object and restores it after the frame is drawn. When an object first becomes visible, it joins the group that currently covers less area, with larger objects assigned first, and it keeps its sign for the rest of the video. Very dark paints and full-stage backdrops keep $q_o=0$.

Writing $a_t$ and $b_t$ for the fractions of the frame covered by groups $A$ and $B$, balancing the areas gives two properties that are analyzed in \cref{sec:theory}. The frame mean moves only by $(a_t-b_t)\,d_t$, which is small when the groups are balanced, and the contrast between the groups moves by $2d_t$ whatever the balance is.

Some scenes contain only thin lines on an empty stage, and their foreground is too small to average out compression noise. A \emph{coverage router} therefore renders two probe frames, the first and the middle one, measures $a_t$ and $b_t$, and selects object mode when at least one probe satisfies $a_t+b_t\ge 0.06$ and $\min(a_t,b_t)\ge 0.025$. Otherwise \rmark{} falls back to a \emph{global mode} that adds $d_t$ to the whole frame, with $\beta_Y$ reduced from $1.00$ to $0.50$ on dark scenes, and also carries pilot symbols in small shifts of the animation clock. Global mode does not touch individual objects, so it also serves engines for which we have no paint interface, such as Blender and Three.js. We write \rmg{} for the variant that always uses the global mode, together with a detector that has only the global branch. The comparison with \rmg{} shows the combined effect of routing, carrier, amplitude, and detector, and \cref{sec:ablation} varies the color policy and the clock pilots under a common cutoff.

\subsection{Blind Split-Pilot Detection}
\label{sec:detector}
The detector does not know which mode was used, so it runs one branch for each. The global branch averages the pixels that are safe from clipping, removes slow trends, folds the trace modulo $P$, and correlates it with the pilots. This branch has its own phase refinement and reliability weights, given in \cref{app:implementation}. The object branch faces a harder problem: the pilots are known, but the assignment of signs to image regions is not.

\para{Region traces.} The video is divided into $24\times14$ tiles, and the pixels of each tile are grouped by coarse color. Only pixels whose neighborhood is flat and whose color is stable over a short window are kept. Each tile and color pair is one region. The local temporal mean is subtracted from every pixel, and the residuals are averaged within each region. The resulting traces are demodulated in every slot, standardized with scales that do not depend on the key, and centered across regions. For each phase $\phi\in\{0,\dots,P-1\}$, this yields pilot matrices $X_Y\in\R^{12\times R}$ and $X_C\in\R^{24\times R}$ whose rows are pilot slots and whose columns are the $R$ regions.

\para{Fitting on one half, testing on the other.} If $u$ is the vector of true pilot signs, then $X^\top u$ is large and positive on regions of group $A$ and large and negative on regions of group $B$, so it is a natural estimate of the spatial pattern. Scoring this estimate on the same pilots would reward any key, because the fit adapts to noise. We therefore split the pilots into two folds. Let $u_i(\theta)$ hold the pilot signs of fold $i\in\{1,2\}$ and zeros elsewhere, with chrominance pairs rotated by an angle $\theta$ that models a hue shift. With $H=XX^\top$ and $w_i=X^\top u_i(\theta_i)$, the score of $X\in\{X_Y,X_C\}$ is
\begin{equation}
  \SX=\frac{1}{2\sqrt{E}}\sum_{i=1}^{2}
  \frac{\overbrace{u_i(\theta_i)^\top H\,u_{3-i}(\theta_i)}^{\text{pattern fitted on fold $i$, tested on fold $3-i$}}}
       {\sqrt{\norm{w_i}^2+0.12\,E}},
  \qquad E=\max\Bigl(1,\tfrac1P\sum_{\phi}\tr H_\phi\Bigr).
  \label{eq:split}
\end{equation}
The angle is $\theta_i=0$ for luminance. For chrominance it is fitted on fold $i$ alone, and with $\alpha=X^\top u_i(0)$ and $\gamma=X^\top u_i(\pi/2)$ it equals $\tfrac12\atantwo\bigl(2\alpha^\top\gamma,\norm{\alpha}^2-\norm{\gamma}^2\bigr)$, clipped to $[-\pi/3,\pi/3]$. The phase is chosen to maximize $S_Y+S_C$ plus a small motion term that is active only when edges move.

\para{Decoding.} In the object branch, all 36 pilots at the selected phase are used to refit the region weights. For each payload slot, the detector subtracts the weighted mean of the negative regions from that of the positive regions, which cancels any offset common to the frame, and passes the resulting soft values to an exact 64-state Viterbi decoder.

\subsection{Score Calibration and Speed Search}
\label{sec:calibration}
\para{Rank test against wrong keys.} Each branch $b\in\{G,O\}$ compares its best score over all phases with the best scores of $N_b$ wrong keys and reports the Monte Carlo rank~\citep{north2002note,phipson2010permutation}
\begin{equation}
  p_b=\frac{1+\#\{\text{wrong-key scores}\ge\text{observed}\}}{N_b+1},
  \quad
  p_{\mathrm{uni}}=\min\bigl(1,\,2\min(p_G,p_O)\bigr),
  \quad Z=-\Phi^{-1}(p_{\mathrm{uni}}),
  \label{eq:fusion}
\end{equation}
where $\Phi$ is the standard normal distribution function. The factor 2 pays for taking the better branch, and the payload is decoded from that branch. The test rests on the exchangeability of keys. A clip is \emph{detected} if $Z$ strictly exceeds a cutoff frozen in advance on wrong keys, and \emph{verified} if, in addition, all 32 bits are correct.

\para{Speed search.} Playing a video at $v$ times its speed changes the period from $P$ to $P/v$ frames. The variant \rmark+Sync resamples the traces to a candidate number of source frames and repeats the test above for speeds between $0.900$ and $1.120$, first on a grid of step $0.005$ and then with step $0.001$ around the two best lengths. Only pilots are used to choose the speed, and the payload is decoded once at the end. Taking the best result over many lengths makes the rank test more demanding, and \cref{thm:rank} shows how large the null bank must be for the object branch to remain usable.

\section{Theoretical Analysis}
\label{sec:theory}
In this section, we present a theoretical analysis of \rmark. We first state what execution removes, then give conditions under which the opposed contrast and the payload survive, and finally study the statistics of the blind detector under wrong keys. All proofs are in \cref{app:proofs}.

\subsection{What Execution Removes}
\label{sec:gap}
The first result formalizes why a watermark for code-rendered video cannot rely on the source.

\begin{proposition}[Execution erases source-level evidence]
\label[proposition]{prop:gap}
Fix the key held by the verifier. Let $\mathcal{C}^{w}$ and $\mathcal{C}$ be a program marked with this key and an unmarked program, both random, let $\mathcal{R}$ be a renderer, and let $\eta=\TV\bigl(\mathcal{R}(\mathcal{C}^{w}),\mathcal{R}(\mathcal{C})\bigr)$ be the total variation distance between the laws of the rendered videos. For every transformation $\mathcal{A}$, possibly random, and every detector $D$ that sees only the transformed video and the key,
\begin{equation*}
  \bigl|\,\underbrace{\Pp\bigl[D(\mathcal{A}(\mathcal{R}(\mathcal{C}^{w})))=1\bigr]}_{\text{true-positive rate}}-\underbrace{\Pp\bigl[D(\mathcal{A}(\mathcal{R}(\mathcal{C})))=1\bigr]}_{\text{false-positive rate}}\bigr|\;\le\;\eta .
\end{equation*}
In particular, if marking changes only names, comments, or token choices that leave the frames of every program unchanged, then $\eta=0$ and no detector does better than chance.
\end{proposition}

A watermark for this setting must therefore change the rendered frames, and the question becomes which change is both invisible and stable.

\subsection{Survival of the Opposed Contrast}
\label{sec:survival}
Fix a frame $t$ and write $r_t=V^{w}_t-V_t$ for the change made by \rmark. Let groups $A$ and $B$ cover disjoint, opaque, unclipped regions with area fractions $a_t$ and $b_t$, and let $\mu_A$ and $\mu_B$ denote averages over these regions.

\begin{theorem}[Opposed contrast]
\label{thm:contrast}
Under \cref{eq:render}, the following hold.
\begin{enumerate}
  \item The frame mean of $r_t$ is $(a_t-b_t)\,d_t$, which vanishes when the areas are balanced.
  \item For every offset $h_t\in\R^3$ added to the whole frame, $\mu_A(r_t+h_t)-\mu_B(r_t+h_t)=2d_t$.
  \item The change is constant inside every object, so its spatial variance there is zero.
  \item The mean squared change is $(a_t+b_t)\norm{d_t}^2/3$. At constant coverage, this improves PSNR by $-10\log_{10}(a+b)$ dB over adding $d_t$ to the whole frame.
\end{enumerate}
\end{theorem}

\cref{thm:contrast} captures the design. Item 2 is the reason why a uniform shift of the frame, such as the correction applied by global de-flickering, leaves the signal intact up to rounding and clipping. Item 3 explains why the interior of an object stays free of texture. Item 4 states the price of a frame-wide carrier: with 20\% foreground coverage, object mode saves 7.0 dB at equal amplitude.

\begin{remark}[Rounding and clipping]
Rendered frames are stored with 8 bits. For integer paint values, rounding replaces $d_t$ by its rounded value everywhere, so items 1 to 3 continue to hold with that value. Backdrops at pure black or white clip half of a frame-wide pattern, which lowers the distortion of the global mode and makes item 4 an upper reference for such scenes. \Cref{app:distortion} compares the law with measured values scene by scene.
\end{remark}

We next ask which transformations preserve the payload. The relevant quantity is how well they preserve the \emph{mean color of a region}, not individual pixels.

\begin{assumption}[Region-mean fidelity]
\label[assumption]{ass:fidelity}
On color axis $a$, the observed mean of group $g\in\{A,B\}$ at frame $t$ of a slot is
\[
y_g(t)=\underbrace{\,m_g(t)\,}_{\text{content}}+\underbrace{\,q_g\,\beta_a\,s\,\chi(t)\,}_{\text{watermark}}+\underbrace{\,\xi_g(t)\,}_{\text{distortion}},
\qquad |\xi_g(t)|\le\varepsilon_a,\quad |m_g(t+1)-m_g(t)|\le\lambda_a,
\]
where $s\in\{-1,+1\}$ is the transmitted symbol, $q_A=+1$, $q_B=-1$, and $\chi(t)=+1$ on the first $w_a$ frames of the slot and $-1$ on the last $w_a$.
\end{assumption}

We analyze a receiver that knows the two groups and the phase and observes every slot. It forms the statistic $\rho=\frac{1}{4w_a}\sum_{t\in\text{slot}}\chi(t)\bigl[y_A(t)-y_B(t)\bigr]$, normalized so that $\rho=\beta_a s$ in the absence of drift and distortion. The blind detector of \cref{sec:detector} also has to estimate the groups and weigh the slots by their reliability, and we evaluate it end to end in \cref{sec:exp}.

\begin{theorem}[Survival under bounded region error]
\label{thm:survival}
Under \cref{ass:fidelity}, the following hold.
\begin{enumerate}
  \item Every slot satisfies $|\rho-\beta_a s|\le \varepsilon_a+\tfrac12 w_a\lambda_a$. The sign of the symbol is therefore correct whenever
  \begin{equation}
    \varepsilon_a+\tfrac12\,w_a\,\lambda_a<\beta_a .
    \label{eq:margin}
  \end{equation}
  \item If \cref{eq:margin} fails on at most four payload slots, nearest-codeword decoding of the 64 signs returns the embedded identifier.
  \item Let $e_j=\rho_j/\beta_{a(j)}-s_j$ be the normalized error on payload slot $j$. If $\norm{e}_2<\sqrt{d_{\min}}=\sqrt{10}$, nearest-codeword decoding of the 64 soft values returns the embedded identifier.
\end{enumerate}
\end{theorem}

\cref{thm:survival} shows what an attack has to change. Super-resolution, autoencoder regeneration, and denoising may alter texture and edges heavily, but a symbol survives as long as the distortion of the region mean and the drift of the content together stay below the margin. The result has the form of a robustness certificate: it covers every distortion within the margin and says nothing about distortions beyond it. On still content the drift is close to zero, and the smaller amplitude $\beta_C=0.65$ leaves less room on chrominance. On moving content the term $w_a\lambda_a$ favors the shorter slots of chrominance, so the bound alone does not rank the two axes. Common video formats also store chrominance at a quarter of the luminance resolution, and \cref{sec:axis} examines the outcome on real clips.

Operators that act along time are not covered by \cref{ass:fidelity} with small $\varepsilon_a$, because they mix neighboring symbols. Their effect can be computed exactly.

\begin{proposition}[Box filters along time]
\label[proposition]{prop:filter}
Let $x(t)=\beta\sum_i s_i\,\chi(t-2wi)$ with $\beta>0$ be the watermark part of the contrast trace $\tfrac12[y_A(t)-y_B(t)]$ on an axis with chip width $w$. Let a centered box filter of odd length $\ell\le4w+1$ act on $x$, and let $\kappa_w(\tau)=2w-3|\tau|$ for $|\tau|\le w$, $\kappa_w(\tau)=|\tau|-2w$ for $w\le|\tau|\le2w$, and $0$ otherwise. Away from the ends of the clip, the statistic of slot $j$ becomes
\begin{equation}
  \rho_j=\beta\bigl[g_0\,s_j+g_1\,(s_{j-1}+s_{j+1})\bigr],
  \qquad
  g_k=\frac{1}{2w\,\ell}\sum_{|\tau|\le(\ell-1)/2}\kappa_w(2wk+\tau).
  \label{eq:gains}
\end{equation}
The sign of $s_j$ survives for all neighboring symbols if and only if $g_0>2|g_1|$. Content and distortion add their own filtered correlation to $\rho_j$.
\end{proposition}

\begin{table}[t]
  \centering
  \caption{\textbf{What temporal filters leave of each symbol.} Exact gains from \cref{prop:filter}, the accuracy they imply without noise for random neighbors, and the accuracy measured on the frozen benchmark videos. The frame-global filter is evaluated on the 18 object-routed scenes. The gains of the per-pixel filter hold for both carriers inside still shapes, and its measured values are those of \rmark{} on all 30 scenes.}
  \label{tab:filter}
  \small\setlength{\tabcolsep}{4.8pt}
\begin{tabular}{llcccccc}
\toprule
\head Filter & Carrier & Axis & Own gain $g_0$ & Neighbor gain $g_1$ & $g_0>2|g_1|$ & Noise-free & Measured \\
\midrule
\ours Frame-global, 9 frames & object & $Y$ & $1$ & $0$ & yes & 100\% & 99.0\% \\
\ours  &  & $C$ & $1$ & $0$ & yes & 100\% & 98.2\% \\
\addlinespace[2pt]
Frame-global, 9 frames & global & $Y$ & $1/6$ & $-5/36$ & no & 75\% & 66.0\% \\
 &  & $C$ & $0$ & $1/18$ & no & 50\% & 55.3\% \\
\addlinespace[2pt]
Per-pixel, 5 frames & both & $Y$ & $11/20$ & $-3/40$ & yes & 100\% & 85.4\% \\
 &  & $C$ & $1/10$ & $-3/20$ & no & 75\% & 57.0\% \\
\bottomrule
\end{tabular}

\end{table}

\cref{tab:filter} evaluates \cref{eq:gains} for the two filters in our benchmark. Global de-flickering corrects only the frame mean, so by \cref{thm:contrast} it leaves the object contrast unchanged. The same filter acts in full on the global mode, whose chrominance gain becomes exactly zero. Local smoothing is different. It averages 5 frames at every pixel whose color is stable, which includes the interiors of still flat shapes. Luminance symbols keep their sign, but on chrominance the interference of the two neighbors exceeds the symbol itself. Since 56 of the 64 payload symbols travel on chrominance and our decoder treats symbols one by one, decoding almost always fails. Whether a decoder that models this interference could recover the payload is an open question.

\subsection{Guarantees for Blind Detection}
\label{sec:detection-theory}
We now turn to false positives. A wrong key produces pilot signs that are unrelated to the video, which we model as follows.

\begin{assumption}[Random wrong keys]
\label[assumption]{ass:keys}
Under a wrong key, the luminance pilot signs and the $C_b$ pilot signs are independent and uniform on $\{-1,+1\}$. The $C_r$ signs equal the $C_b$ signs times a balanced relation vector that is independent of them, the two folds depend on the key only through this relation vector, and all signs are independent of the video.
\end{assumption}

This is the usual idealization of a keyed pseudorandom generator, and it matches how the implementation draws its pilots.

\begin{theorem}[Held-out pilot scores]
\label{thm:heldout}
Fix any video, marked or not, and any phase with $H\ne0$, and let $\SX$ be the score in \cref{eq:split}. Under \cref{ass:keys}, the following hold.
\begin{enumerate}
  \item $\E[\SX]=0$.
  \item $\Pp[\SX\ge\tau]\le\exp\Bigl(-\dfrac{\tau^2E}{2\,\nu_X\,\lambda_{\max}(H)}\Bigr)$ for all $\tau>0$, with $\nu_Y=1$ and $\nu_C=2$.
  \item If the numerator of \cref{eq:split} is replaced by $u_i(\theta_i)^\top H\,u_i(\theta_i)$, so that each fold scores its own fit, the result is nonnegative for every key and has a strictly positive mean unless every fitted pattern is zero.
  \item $\SX$ does not change when the regions, which are the columns of $X$, are permuted, or when $X$ is replaced by $-X$.
\end{enumerate}
\end{theorem}

Items 1 and 3 state the case for splitting the pilots. With 422 regions and 12 luminance pilots, the fit has far more freedom than data, and scoring it on its own pilots rewards every key. On the demo scene in \cref{fig:mechanism}(c), 4{,}000 wrong keys have a mean score of 0.93 when the fit scores itself and 0.001 when it is held out. Item 4 explains why the detector needs no registration. Rotating the frame by 180 degrees approximately permutes the regions, up to a shift of the sampling grid, and it does not matter which group was called $A$.

\begin{remark}[Selection over phases]
The detector reports the maximum over 160 phases, and taking a maximum shifts scores upward even under a wrong key. \cref{thm:heldout} therefore describes each phase, while the decision itself relies on the rank test in \cref{eq:fusion}, whose replicates repeat the entire search.
\end{remark}

\begin{theorem}[Validity and rank ceiling]
\label{thm:rank}
Given the video, let $\mathcal{L}$ be a fixed set of $L$ lengths that contains every length the search may evaluate, and let the detector take the best result over the lengths it does evaluate. Assume that, given the video, a wrong test key and the keys of each null bank are exchangeable. Let $\bar Z(N)=-\Phi^{-1}\bigl(2/(N+1)\bigr)$.
\begin{enumerate}
  \item For every $\alpha\in(0,1)$, $\Pp[p_{\mathrm{uni}}\le\alpha]\le\alpha$ at each length, and the smallest value over the evaluated lengths is at most $\alpha$ with probability at most $L\alpha$.
  \item If the object branch attains the best result, then $Z\le\bar Z(N_O)$, however strong the watermark is.
  \item Under a wrong key, $\Pp[Z\ge\bar Z(N_O)]\le 2L/(N_O+1)$. Accepting an object-branch result at its ceiling thus has a false-positive rate of at most $\alpha$ whenever
  \begin{equation}
    N_O\;\ge\;\frac{2L}{\alpha}-1 .
    \label{eq:budget}
  \end{equation}
\end{enumerate}
\end{theorem}

\cref{thm:rank} turns a calibration detail into a design rule. A related question, how much testing a certified decision needs, has been studied for updates of learning agents~\citep{li2026retention}. For the longest benchmark clips at $1.05\times$ speed, the range of speeds covers $L=45$ distinct lengths, so $N_O=8{,}999$ draws suffice for a 1\% test at the ceiling. With 4{,}095 object draws, the ceiling is $\bar Z=3.297$ and the bound in item 3 is 2.2\%. The cutoff frozen on wrong keys then falls exactly on the ceiling, and a strict test rejects every object-branch clip however clean the signal is. With 32{,}768 draws, the bound is 0.27\%, the ceiling rises to 3.842, and the frozen cutoff of 3.427 admits object ranks 1 to 4. \cref{sec:speed} shows the effect on real clips.

\section{Experiments}
\label{sec:exp}

In this section, we evaluate \rmark{} along six questions: whether it preserves flat regions, how it withstands redistribution and removal attacks, whether it carries over to other engines, what object access contributes, whether failures occur where \cref{sec:theory} predicts them, and whether playback speed can be recovered blindly.

\subsection{Setup}
\label{sec:setup}
\para{Scenes.} We use 30 code-rendered scenes at 1280$\times$720 and 30 frames per second. Sixteen are HTML/SVG/JS shots based on ten VibeVideoBench stories~\citep{diao2026vibevideobench}, eight written by a GLM model and eight by a Qwen model, with a length of 3 to 6 seconds. Fourteen are Manim scenes of 7 seconds that we wrote to cover pure-black, dark, light, and rich-motion styles. The router selects object mode for 18 scenes, 14 HTML and 4 Manim, and global mode for the other 12.

\para{Self-made scenes.} The benchmark consists mostly of flat 2D graphics. To cover richer content, we also produced ten scenes as code at 1920$\times$1080 with 320 frames each: six in Blender, three in Three.js, and one in Manim. They contain textured surfaces, lighting, water, and camera motion, and \cref{fig:gallery} shows all of them. They took no part in calibration and are scored at the cutoff frozen on the benchmark. We use some of them for visual comparison and report their recovery separately in \cref{sec:selfmade}, so all counts out of 30 or 330 refer to the benchmark alone.

\para{Baselines and payload.} We compare against five post-hoc watermarks: VideoSeal~\citep{fernandez2024videoseal}, PixelSeal~\citep{soucek2025pixelseal}, TrustMark-Q~\citep{bui2025trustmark}, RivaGAN~\citep{zhang2019rivagan}, and a classical DWT-DCT-SVD scheme. All methods embed the same 32-bit identifier into the same lossless masters. Methods with a larger native capacity spend it on repetition: VideoSeal and PixelSeal repeat each bit 8 times, and TrustMark-Q 3 times. We also report \rmg, our own frame-wide variant.

\para{Decision rule.} A clip counts as \emph{verified} only if all 32 bits are correct and the detection score exceeds a cutoff. The cutoff of each method is the 99th percentile of its scores under wrong keys, so the nominal false-positive rate is 1\%. The cutoffs of \rmark, \rmg, VideoSeal, and PixelSeal come from the redistribution conditions, those of the other methods from a pilot study on six scenes, and all of them stay fixed for the full stress test. At these cutoffs, no clean video triggers a detection with the true key for any method except RivaGAN, which has one in 30. \Cref{app:protocol} reports false-positive rates on fresh keys and on stories left out of the calibration.

\subsection{Flat-Region Purity and Fidelity}
\label{sec:purity}

\begin{figure}[t]
  \centering
  \includegraphics[width=\linewidth]{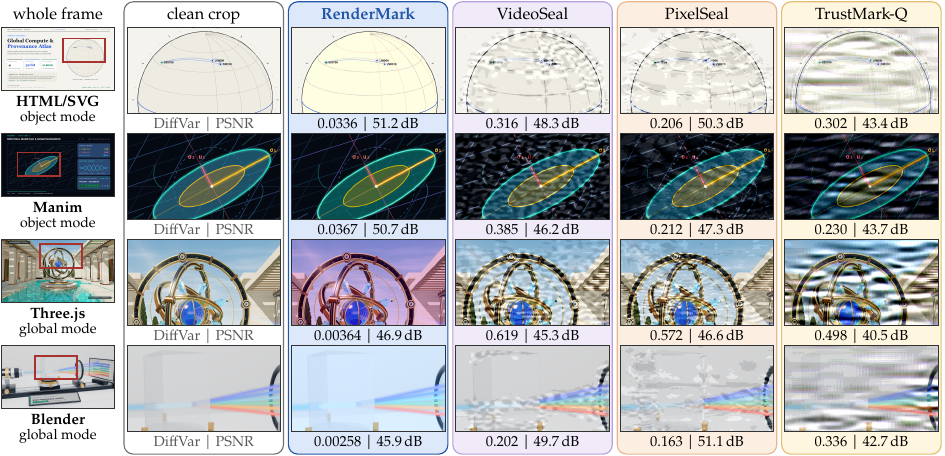}
  \caption{\textbf{Watermarks under amplification in four renderers.} The color change of each method is multiplied by 20 and added back to a crop of the clean frame. Red boxes mark the crops. In object mode, \rmark{} shifts whole objects, such as the globe, and leaves the backdrop unchanged. In global mode, it tints the frame evenly. The post-hoc methods add mottling, streaks, or halos. DiffVar is the variance of the luminance change in $5\times5$ windows, averaged over the shown frame, and lower values mean less added texture. PSNR refers to the same frame. \cref{fig:puritybench} shows three benchmark scenes.}
  \label{fig:purity}
\end{figure}

\begin{table}[t]
  \centering
  \caption{\textbf{Visual quality.} FlatVar is the variance of luminance in $5\times5$ windows, averaged over pixels whose $19\times19$ neighborhood has a constant color in the clean video. BG dtLab is the mean frame-to-frame color change of the backdrop in Lab space. \cref{app:quality} gives the details. Values are measured on lossless masters against the clean render. Bold marks the best value in each block.}
  \label{tab:quality}
  \small\setlength{\tabcolsep}{7pt}
\begin{tabular}{lccccccc}
\toprule
\head & \multicolumn{2}{c}{Flat regions} & \multicolumn{4}{c}{Fidelity} & Backdrop \\
\head Method & FlatVar \down & Exactly zero \up & PSNR \up & SSIM \up & VMAF \up & LPIPS \down & BG dtLab \down \\
\midrule
\multicolumn{8}{l}{\textit{All 30 scenes}} \\
\ours RenderMark & \best{0.00423} & 24/29 & 47.42 & \best{0.9973} & 96.03 & 0.00106 & 0.428 \\
RM-Global & 0.00425 & \best{26/29} & 38.68 & 0.9934 & 93.59 & 0.00162 & 0.803 \\
\addlinespace[2pt]
VideoSeal & 0.01716 & 0/29 & \best{51.55} & 0.9971 & 95.65 & \best{0.00050} & \best{0.055} \\
PixelSeal & 0.04141 & 0/29 & 50.79 & 0.9803 & \best{96.88} & 0.00120 & 0.056 \\
\midrule
\multicolumn{8}{l}{\textit{The 18 object-routed scenes}} \\
\ours RenderMark & \best{0.00003} & 13/17 & \best{52.21} & \best{0.9999} & \best{97.64} & \best{0.00038} & 0.017 \\
RM-Global & 0.00006 & \best{15/17} & 37.65 & 0.9932 & 93.58 & 0.00135 & 0.670 \\
\addlinespace[2pt]
VideoSeal & 0.01846 & 0/17 & 51.13 & 0.9971 & 95.84 & 0.00047 & \best{0.001} \\
PixelSeal & 0.04341 & 0/17 & 50.66 & 0.9790 & 96.74 & 0.00105 & \best{0.001} \\
\midrule
\multicolumn{8}{l}{\textit{The 12 scenes in global mode}} \\
\ours RenderMark & \best{0.01019} & \best{11/12} & 40.23 & 0.9936 & 93.61 & 0.00209 & 1.044 \\
RM-Global & \best{0.01019} & \best{11/12} & 40.23 & 0.9936 & 93.59 & 0.00204 & 1.002 \\
\addlinespace[2pt]
VideoSeal & 0.01533 & 0/12 & \best{52.18} & \best{0.9971} & 95.36 & \best{0.00055} & \best{0.136} \\
PixelSeal & 0.03858 & 0/12 & 50.98 & 0.9821 & \best{97.10} & 0.00142 & 0.138 \\
\bottomrule
\end{tabular}

\end{table}

\cref{fig:purity} amplifies the change made by each method in one scene per renderer. In object mode, \rmark{} recolors whole objects, so flat fills stay flat. In global mode, it moves the whole frame by the same small step. The post-hoc methods leave grain on fills or halos around text. DiffVar measures the texture that a method adds and also applies to scenes without flat regions. In all four frames, it is at least five times lower for \rmark{} than for each post-hoc method. PSNR does not reflect this difference. On the Blender scene, VideoSeal and PixelSeal reach 49.7 and 51.1 dB against 45.9 dB for \rmark, because global mode changes every pixel slightly.

\begin{figure}[t]
  \centering
  \begin{minipage}[c]{0.49\linewidth}
    \includegraphics[width=\linewidth]{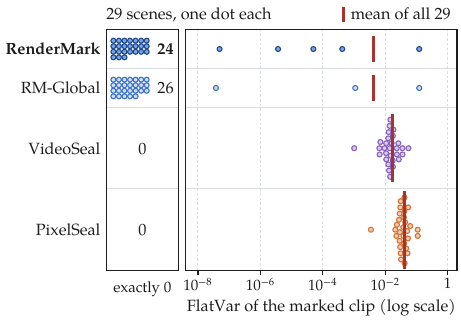}
  \end{minipage}\hfill
  \begin{minipage}[c]{0.47\linewidth}
    \caption{\textbf{FlatVar per scene.} Each dot is one of the 29 scenes with constant-color regions. The left box collects scenes whose measured variance is zero, which happens on 24 scenes for \rmark, on 26 for \rmg, and on none for VideoSeal and PixelSeal. Red ticks mark the means.}
    \label{fig:flatvar}
  \end{minipage}
\end{figure}

\cref{tab:quality} and \cref{fig:flatvar} measure flat regions on the benchmark. On the 29 scenes that contain constant-color regions, the FlatVar of \rmark{} is lower than that of both VideoSeal and PixelSeal on 28 (two-sided sign test, $p=1.1\times10^{-7}$), and the measured value is zero on 24, in line with item 3 of \cref{thm:contrast}. The classical DWT-DCT-SVD scheme has a lower mean than \rmark, 0.0027 against 0.0042 (\cref{tab:stress}), at a PSNR of 39.37 dB. Nearly all of the remaining mean comes from one scene in global mode, on which \rmg{} has the same value.

Averages over all scenes hide the effect of the router, so \cref{tab:quality} also reports the two routes. On the 18 object-routed scenes, \rmark{} has the highest PSNR of the four methods, 52.21 dB, and the highest SSIM and VMAF. On the 12 scenes in global mode, PSNR falls to 40.23 dB, because the whole frame moves and the clock pilots shift content by up to 0.44 frames. The learned baselines are the better choice for fidelity there.

On 14 of the 18 object-routed scenes, the marked and clean frames are identical inside the backdrop mask. On the other four, the largest difference is 1 or 2 code values. VideoSeal and PixelSeal also change the backdrop less over time than \rmark{} on both routes, although the difference is small on object-routed scenes.

\subsection{Redistribution}
\label{sec:redistribution}

\begin{table}[t]
  \centering
  \caption{\textbf{Redistribution.} Number of clips with a verified 32-bit identifier. The last column plays the clip at $1.05\times$ speed without speed search; \cref{sec:speed} reports \rmark{} with the search. Bold marks the best value in each block.}
  \label{tab:redis}
  \small\setlength{\tabcolsep}{5pt}
\begin{tabular}{lcccccccc}
\toprule
\head & & & Crop, & Crop, 480p, & Global & Deflicker, & Local & $1.05\times$, \\
\head Method & Native & CRF 28 & 480p & color & deflicker & crop, 480p & smoothing & no search \\
\midrule
\multicolumn{9}{l}{\textit{All 30 scenes}} \\
\ours RenderMark & 28 & 28 & 27 & 25 & 18 & 16 & 1 & 0 \\
RM-Global & \best{30} & 28 & \best{28} & \best{28} & 1 & 1 & 0 & 0 \\
\addlinespace[2pt]
VideoSeal & 27 & 19 & 5 & 3 & 21 & 7 & 22 & 18 \\
PixelSeal & \best{30} & \best{29} & 25 & 23 & \best{29} & \best{25} & \best{29} & \best{29} \\
\midrule
\multicolumn{9}{l}{\textit{The 18 object-routed scenes}} \\
\ours RenderMark & 16 & 17 & \best{17} & 14 & \best{18} & \best{16} & 1 & 0 \\
RM-Global & \best{18} & \best{18} & \best{17} & \best{17} & 1 & 1 & 0 & 0 \\
\addlinespace[2pt]
VideoSeal & 15 & 12 & 3 & 2 & 13 & 5 & 13 & 11 \\
PixelSeal & \best{18} & \best{18} & 16 & 13 & \best{18} & \best{16} & \best{18} & \best{18} \\
\bottomrule
\end{tabular}

\end{table}

\cref{tab:redis} covers the changes a clip undergoes when it is shared. Under cropping, downscaling to 480p, and a color adjustment, \rmark{} verifies 25 of 30 clips and \rmg{} 28, against 23 for PixelSeal and 3 for VideoSeal. Global de-flickering separates the two carriers as \cref{thm:contrast} predicts. The frame-wide variant drops to 1 clip, whereas \rmark{} verifies all 18 object-routed scenes and loses the 12 scenes that had to use the global mode.

Over all 30 scenes, PixelSeal is the stronger method under these conditions. It verifies more clips than \rmark{} in six of the eight columns, including 29 against 18 under global de-flickering, and \rmark{} leads only in the two columns that crop without de-flickering. The gap is widest for two changes along time. Local temporal smoothing over 5 frames leaves \rmark{} one verified clip and \rmg{} none, while PixelSeal keeps 29, and a change of playback speed requires the search of \cref{sec:speed}. Both follow from carrying the signal along time. The other three baselines were run only in the stress test below.

\subsection{Removal Attacks}
\label{sec:stress}

\begin{figure}[t]
  \centering
  \includegraphics[width=\linewidth]{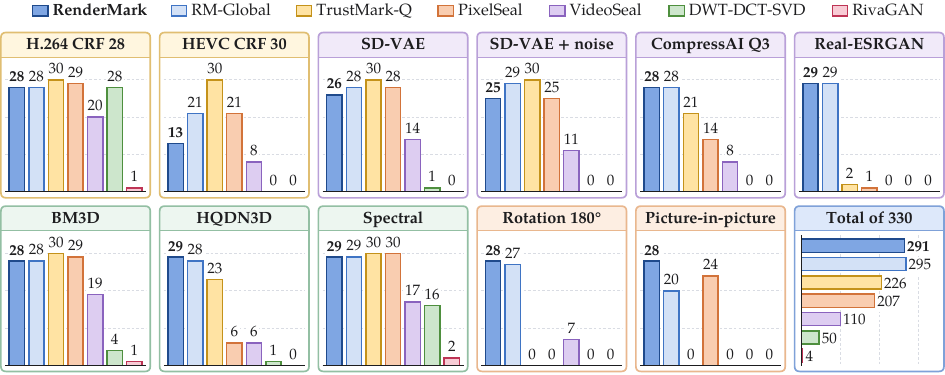}
  \caption{\textbf{Verified clips under 11 attacks.} Bars count the scenes, out of 30, whose 32-bit identifier is verified. Panel colors group the attacks into codecs, learned models, filters and optimization, and geometry. The last panel gives the total over 330 clips per method.}
  \label{fig:stress}
\end{figure}

\begin{table}[t]
  \centering
  \caption{\textbf{Summary of the stress test.} W / L / T counts the scenes on which a method verifies more, fewer, or as many of the 11 attacked clips as \rmark, with a two-sided sign test. Pipeline time is the total for six scenes and 1{,}155 frames on an Apple M4. The \rmark{} time is measured end to end, and the other times add separately measured embedding time to the clean render. Detection of RivaGAN and DWT-DCT-SVD assumes that the payload is known.}
  \label{tab:stress}
  \small\setlength{\tabcolsep}{6pt}
\begin{tabular}{lccccccc}
\toprule
\head & \multicolumn{2}{c}{Clips out of 330} & \multicolumn{2}{c}{Scenes vs.\ RenderMark} & \multicolumn{3}{c}{Quality and cost} \\
\head Method & Verified \up & Detected \up & W / L / T & $p$ & FlatVar \down & PSNR \up & Pipeline (s) \down \\
\midrule
\ours RenderMark & 291 & 318 & n/a & n/a & 0.0042 & 47.42 & \best{33.9} \\
RM-Global & \best{295} & \best{327} & 10 / 3 / 17 & $0.09$ & 0.0043 & 38.68 & n/a \\
\addlinespace[2pt]
TrustMark-Q & 226 & 248 & 3 / 27 / 0 & $8.4\times10^{-6}$ & 0.1005 & 46.14 & 98.4 \\
PixelSeal & 207 & 267 & 3 / 27 / 0 & $8.4\times10^{-6}$ & 0.0414 & 50.79 & 90.3 \\
VideoSeal & 110 & 203 & 2 / 27 / 1 & $1.6\times10^{-6}$ & 0.0172 & \best{51.55} & 83.9 \\
DWT-DCT-SVD & 50 & 195 & 1 / 29 / 0 & $5.8\times10^{-8}$ & \best{0.0027} & 39.37 & 1095.9 \\
RivaGAN & 4 & 140 & 0 / 29 / 1 & $3.7\times10^{-9}$ & 0.0349 & 41.11 & 392.7 \\
\bottomrule
\end{tabular}

\end{table}

The stress test applies 11 attacks to every scene and method, which gives 2{,}310 attacked clips. The attacks cover H.264 and HEVC compression, autoencoder regeneration with and without latent noise, learned compression, super-resolution, a spectral attack bounded by a perceptual distance, BM3D and HQDN3D denoising, a 180-degree rotation, and a picture-in-picture layout with overlays. \cref{fig:stress} and \cref{tab:stress} report the results, and \cref{app:attacks} lists every setting.

\rmark{} verifies 291 of 330 clips and \rmg{} 295. The difference between them is not significant ($p=0.09$, or $p=0.29$ when scenes of the same story are grouped). The strongest post-hoc baseline, TrustMark-Q, verifies 226, and \rmark{} verifies more attacked clips than each baseline on at least 27 of the 30 scenes. The advantage over every baseline remains significant with grouped stories ($p<10^{-5}$). The gap is widest where an attack rebuilds texture or changes the frame geometry. Under Real-ESRGAN, both variants verify 29 clips and no baseline verifies more than 2. After a 180-degree rotation, \rmark{} verifies 28 clips, and the baselines between 0 and 7. In the picture-in-picture layout, \rmark{} verifies 28 clips and \rmg{} 20. Most of this difference comes from the object-routed scenes, with 17 against 11 of 18.

The picture is not uniform. TrustMark-Q verifies more clips than \rmark{} under six of the 11 attacks, and the lead of \rmark{} comes mainly from Real-ESRGAN, rotation, and picture-in-picture, where TrustMark-Q verifies 2, 0, and 0 clips. Under both autoencoder attacks, TrustMark-Q verifies all 30 clips, and \rmark{} loses 4 and 5. HEVC at CRF 30 is the weakest point of \rmark, with 13 verified clips against 30 for TrustMark-Q, although 25 of the 30 are still detected. Of the 39 clips that \rmark{} misses, 11 come from a single scene that shows thin lines on pure black and fails under every attack, and another 16 come from HEVC.

\subsection{Self-Made Scenes from Other Engines}
\label{sec:selfmade}

\begin{figure}[t]
  \centering
  \includegraphics[width=\linewidth]{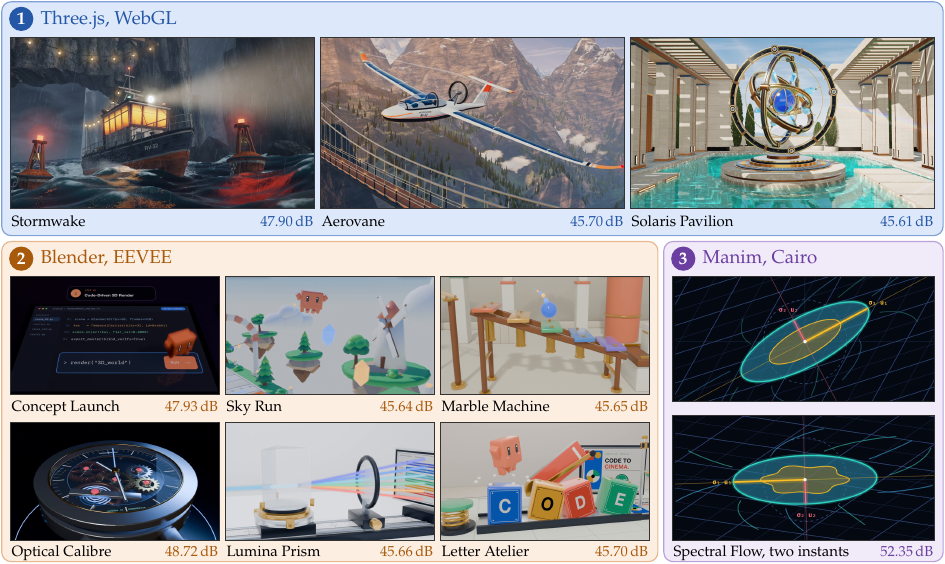}
  \caption{\textbf{The ten self-made scenes.} Frames of the exported videos, all of which carry a 32-bit identifier. Three.js and Blender scenes use global mode, and the Manim scene uses object mode. Numbers give the PSNR of the marked video against a render with the same clock. Screen overlays are cropped, and any remaining text belongs to the scenes.}
  \label{fig:gallery}
\end{figure}

\begin{table}[t]
  \centering
  \caption{\textbf{Self-made scenes at the frozen cutoff.} A check mark means that the clip is verified. The three other clips are detected, and the number gives their correct bits. Export is the published 1080p file in H.264 at CRF 17. The last column counts accepted wrong keys, with five keys per scene.}
  \label{tab:selfmade}
  \small\setlength{\tabcolsep}{3.9pt}
\begin{tabular}{lcccccccccc}
\toprule
\head & & \multicolumn{5}{c}{Codecs and filters} & \multicolumn{3}{c}{Geometry} & Wrong \\
\head Scene & PSNR (dB) & Export & H.264 & HEVC & HQDN3D & Deflicker & Rotation & Crop & PiP & keys \\
\midrule
\multicolumn{11}{l}{\textit{Blender, global mode}} \\
Concept Launch & 47.93 & \yes & \yes & \yes & \yes & \yes & \yes & \yes & \yes & 0/5 \\
Sky Run & 45.64 & \yes & \yes & \yes & \yes & \yes & \yes & \yes & \yes & 0/5 \\
Marble Machine & 45.65 & \yes & \yes & \yes & \yes & \yes & \yes & \yes & \yes & 0/5 \\
Optical Calibre & 48.72 & \yes & \yes & \yes & \yes & \yes & \yes & \yes & \cellcolor{rmwarm}18/32 & 0/5 \\
Lumina Prism & 45.66 & \yes & \yes & \yes & \yes & \yes & \yes & \yes & \yes & 0/5 \\
Letter Atelier & 45.70 & \yes & \yes & \yes & \yes & \yes & \yes & \yes & \yes & 0/5 \\
\midrule
\multicolumn{11}{l}{\textit{Three.js, global mode}} \\
Stormwake & 47.90 & \yes & \yes & \yes & \yes & \yes & \yes & \yes & \cellcolor{rmwarm}28/32 & 0/5 \\
Aerovane & 45.70 & \yes & \yes & \yes & \yes & \yes & \yes & \yes & \yes & 0/5 \\
Solaris Pavilion & 45.61 & \yes & \yes & \yes & \yes & \yes & \yes & \yes & \cellcolor{rmwarm}14/32 & 0/5 \\
\midrule
\multicolumn{11}{l}{\textit{Manim, object mode}} \\
Spectral Flow & 52.35 & \yes & \yes & \yes & \yes & \yes & \yes & \yes & \yes & 1/5 \\
\midrule
\ours All ten scenes & 47.09 & 10/10 & 10/10 & 10/10 & 10/10 & 10/10 & 10/10 & 10/10 & 7/10 & 1/50 \\
\bottomrule
\end{tabular}

\end{table}

Our object interface covers HTML/SVG and Manim, so the nine scenes from Blender and Three.js use global mode, and the Manim scene uses object mode. The results in \cref{tab:selfmade} therefore show whether the packet and the detector carry over to textured, lit, and moving content. They do not test object groups in 3D scenes.

At the cutoff frozen on the benchmark, all 80 transformed clips are detected and 77 are verified. The three failures all occur in the picture-in-picture layout, where the score passes the cutoff but only 14, 18, and 28 of the 32 bits are correct. Every clip is verified under HEVC at CRF 30, the weakest point of \rmark{} on the benchmark. A likely reason is that these clips have a higher resolution and span two full periods of the packet, so each symbol is observed twice. One of 50 wrong keys is accepted, which is compatible with the nominal rate of 1\% at this sample size.

Fidelity follows the distortion law. The six bright scenes in global mode reach 45.61 to 45.70 dB, close to the 45.50 dB that \cref{app:distortion} derives for a frame-wide offset with $\beta_Y=1.00$. The three dark ones reach 47.90 to 48.72 dB, in line with the lower luminance amplitude used on dark scenes, and the Manim scene reaches 52.35 dB in object mode. The post-hoc baselines were not attacked on these scenes, so the set supports no ranking of methods. \Cref{app:selfmade} gives the settings and shows transformed frames.

\subsection{What Object Access Contributes}
\label{sec:ablation}

\begin{table}[t]
  \centering
  \caption{\textbf{Color policy and clock pilots.} Eight object-routed scenes, four HTML and four Manim. PSNR is measured against a clean render with the same clock, so it reflects only the color change. The clock setting applies to the renderer and to the detector. Flicker is one minus the VBench flicker score.}
  \label{tab:ablation}
  \small\setlength{\tabcolsep}{6pt}
\begin{tabular}{llcccccc}
\toprule
\head & & \multicolumn{3}{c}{Quality} & \multicolumn{3}{c}{Verified (of 8)} \\
\head Color policy & Clock & PSNR \up & BG dtLab \down & Flicker \down & CRF 28 & Crop, color & Deflicker \\
\midrule
Global & on & 47.88 & 0.6388 & 0.00228 & \best{8} & 7 & 1 \\
Global & off & 47.88 & 0.6384 & 0.00228 & \best{8} & \best{8} & 1 \\
\addlinespace[2pt]
Opposed objects & on & 54.05 & \best{0.0311} & \best{0.00057} & 6 & 6 & 6 \\
\ours Opposed objects & off & \best{54.06} & \best{0.0311} & 0.00058 & 7 & 5 & \best{7} \\
\bottomrule
\end{tabular}

\end{table}

\cref{tab:ablation} crosses the two design choices on eight object-routed scenes. With the clock held fixed, moving from a frame-wide offset to opposed object groups raises PSNR by 6.18 dB, lowers the frame-to-frame color change of the backdrop by 95.1\%, and lifts verification after global de-flickering from 1 to 7 of 8 clips. This comparison includes the change in luminance amplitude that comes with object mode on four dark or black scenes. The benefit has a price. Object mode uses only the foreground area, and it verifies 5 clips after cropping and recoloring, against 8 for the frame-wide carrier, probably because fewer pixels carry each symbol. Using clock pilots changes verification by at most one clip per condition and cost object mode 12.9 dB of PSNR against the nominal clock, so object mode omits them.

\subsection{Where Errors Occur}
\label{sec:axis}

\begin{figure}[t]
  \centering
  \includegraphics[width=\linewidth]{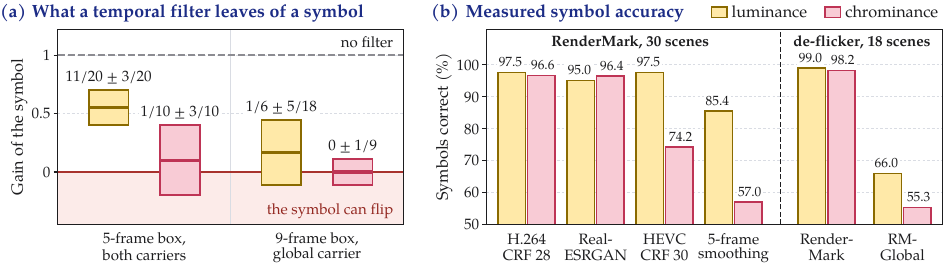}
  \caption{\textbf{Errors concentrate on chrominance.} (a) Exact gains from \cref{prop:filter}, where the 9-frame filter acts on the frame mean and therefore on the global carrier only. Thick lines mark the gain of the symbol itself, and boxes add the interference of both neighbors. A symbol can flip when its box reaches zero. (b) Accuracy of the 64 payload symbols before error correction, for \rmark{} on all scenes and for both variants under global de-flickering on the object-routed scenes. Bars start at the chance level, and erased symbols count one half.}
  \label{fig:axis}
\end{figure}

\cref{thm:survival} and \cref{prop:filter} suggest where to look for errors. Chrominance has the smaller amplitude and shorter slots, so it should suffer more from temporal filters and from codecs that spend few bits on color. We compared the transmitted symbols of all 30 benchmark clips with the soft values of the detector. Of the 39 clips that \rmark{} misses in the stress test, 29 have a lower accuracy on chrominance than on luminance, including all 17 misses under HEVC. \cref{fig:axis}(b) shows the averages. Under HEVC at CRF 30, luminance symbols remain 97.5\% correct while chrominance drops to 74.2\%. Local smoothing leaves luminance at 85.4\% and chrominance at 57.0\%. \cref{tab:filter} predicts this order, with 100\% and 75\% without noise, and rounding, compression, and blind decoding add further losses. Under Real-ESRGAN, both axes stay near their values after plain compression.

These results point to a possible remedy. Moving payload symbols from chrominance to luminance, or lowering the chrominance rate, should help against low-bitrate codecs and temporal filters at the cost of capacity or visibility. We leave this trade-off to future work.

\begin{figure}[t]
  \centering
  \includegraphics[width=\linewidth]{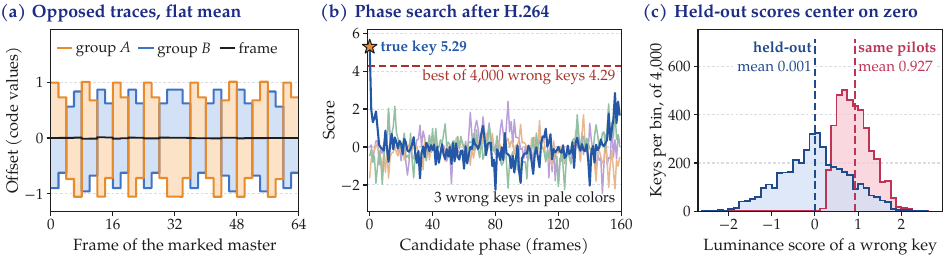}
  \caption{\textbf{The detector on a real scene.} (a) Mean luminance change, in code values, of the two groups and of the whole frame in the first 64 frames of the marked master. The group means use pixels that belong to the same group in all 12 sampled masks. (b) Object-branch score over all phases after H.264 compression at CRF 28, for the true key and three wrong keys. The dashed line is the best score of 4{,}000 wrong keys. (c) Scores of 4{,}000 wrong keys at one fixed phase, with held-out scoring and with scoring on the same pilots that were used for the fit. The scene is the released demo and not part of the benchmark.}
  \label{fig:mechanism}
\end{figure}

\cref{fig:mechanism} shows the same quantities on the released demo scene. The two groups move in opposite directions while the frame mean stays near zero. After compression, the true key gives a single peak at the correct phase, above the best phase of each of 4{,}000 wrong keys. At a fixed phase, held-out scores of wrong keys center on zero, and scores on the fitted pilots do not, as \cref{thm:heldout} states.

\subsection{Blind Speed Search}
\label{sec:speed}

\begin{table}[t]
  \centering
  \caption{\textbf{Speed search.} Verified clips out of 30. The three lower rows use speeds that were not part of the calibration. The last column is the mean absolute error of the recovered speed with 32{,}768 draws.}
  \label{tab:speed}
  \small\setlength{\tabcolsep}{7pt}
\begin{tabular}{lccccc}
\toprule
\head & Fixed speed & \multicolumn{2}{c}{\rmark+Sync} & \rmg+Sync & Speed error \\
\head Condition & \rmark & $N_O=4{,}095$ & $N_O=32{,}768$ & $N_G=32{,}768$ & of \rmark+Sync \\
\midrule
CRF 28, $1.00\times$ & \best{28} & 14 & \best{28} & \best{28} & 0.0010 \\
Crop, 480p, color & 25 & 17 & 23 & \best{27} & 0.0064 \\
Global deflicker & \best{18} & 3 & 17 & 1 & 0.0206 \\
CRF 28, $1.05\times$ & 0 & 13 & \best{27} & \best{27} & 0.0042 \\
\addlinespace[2pt]
\multicolumn{6}{l}{\textit{Speeds not used for calibration}} \\
CRF 28, $0.95\times$ & n/a & n/a & \best{28} & 27 & 0.0018 \\
CRF 28, $1.03\times$ & n/a & n/a & \best{26} & \best{26} & 0.0035 \\
CRF 28, $1.08\times$ & n/a & n/a & 23 & \best{27} & 0.0059 \\
\bottomrule
\end{tabular}

\end{table}

\begin{figure}[t]
  \centering
  \includegraphics[width=\linewidth]{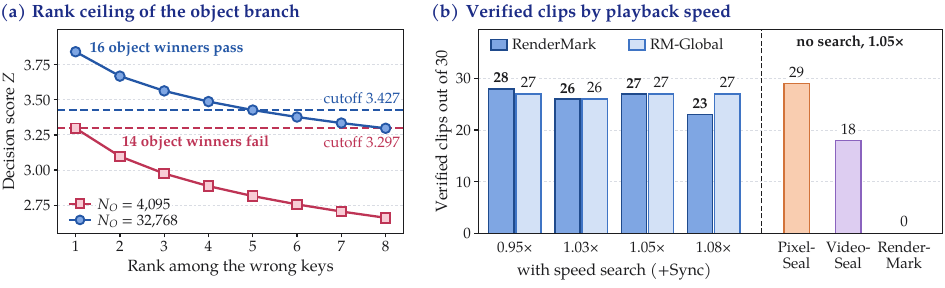}
  \caption{\textbf{Rank ceiling and speed search.} (a) Scores that the object branch can reach at $1.05\times$ with two sizes of its null bank, for ranks 1 to 8. With 4{,}095 draws, rank 1 falls on the cutoff, so none of the 14 clips won by this branch can pass. With 32{,}768 draws, ranks 1 to 4 clear the cutoff, and all 16 clips pass. (b) Verified clips at four playback speeds with speed search, and at $1.05\times$ without it.}
  \label{fig:speed}
\end{figure}

\cref{tab:speed} and \cref{fig:speed} report \rmark+Sync, which searches playback speeds between $0.90\times$ and $1.12\times$ using pilots alone. The effect predicted by \cref{thm:rank} is visible at once. With 4{,}095 object draws, 27 of the 30 clips at $1.05\times$ decode correctly, but only 13 are verified, because all 14 clips won by the object branch sit exactly on the ceiling. With 32{,}768 draws, the same search verifies 27 clips, and no clean clip is accepted. Nothing about the watermark changed between the two rows.

At three speeds that were not used for calibration, \rmark+Sync verifies 77 of 90 clips and \rmg+Sync 80, with wrong-key acceptance rates of 1.03\% and 0.79\%. Over all four speeds, \rmark+Sync verifies 104 of 120 clips. PixelSeal, which does not depend on timing, verifies 29 of 30 clips at $1.05\times$ without any search, so the search closes most of this gap but does not remove it.

\subsection{Cost}
\label{sec:cost}
Marking adds 6.85 ms per frame on an Apple M4: 3.36 ms for HTML scenes and 9.76 ms for Manim scenes. More than half of this is the one-time probing for the router, 4.40 of 7.92 seconds over six scenes. The complete render takes 33.9 seconds instead of 26.0, without a neural network. Based on separately measured embedding times, post-hoc pipelines on the same scenes would take between 83.9 seconds for VideoSeal and 1{,}095.9 seconds for DWT-DCT-SVD. Speed search on cached traces takes 0.71 seconds per clip on an RTX 4090 D, averaged over 30 clips. On the six clips that we timed on both platforms, this implementation is 39 times faster than the CPU version, and the decisions agree on all 48 clips that we compared.

\section{Conclusion}
\label{sec:conclusion}
We studied provenance for videos that language models produce by writing code. Execution discards the source, so marks that do not reach the frames cannot be checked, and post-hoc residuals disturb the flat regions that such videos consist of. \rmark{} instead writes a keyed signal into the paint of foreground objects during rendering, with opposite signs on two balanced groups, and recovers a 32-bit identifier from the exported video and the key alone. Our analysis shows that the opposed contrast is unaffected by a uniform shift of the frame, that an idealized receiver recovers the payload whenever region colors are kept to within a stated margin, that held-out pilot scores have zero mean under wrong keys at each fixed phase, and that the null bank should grow with the number of searched speeds. On 30 scenes and 11 attacks, \rmark{} verifies 291 of 330 clips, 65 more than the strongest post-hoc baseline, and it adds no measured variance to flat regions in 24 of 29 scenes. On ten self-made scenes, nine of them from Blender and Three.js, it verifies 77 of 80 transformed clips without recalibration.

\para{Limitations.} \rmark{} does not lead everywhere. Our frame-wide variant verifies 295 of the 330 clips, so object groups improve fidelity and resistance to global de-flickering but not the total. In the redistribution test, PixelSeal verifies more clips than \rmark{} in six of eight conditions. \rmark{} carries its signal along time and places most of its payload on chrominance. Temporal smoothing of individual pixels and low-bitrate HEVC therefore remain its main weaknesses, and scenes with very little foreground fall back to a frame-wide carrier that global de-flickering can remove. The object interface covers HTML/SVG and Manim, so 3D engines use this fallback as well. The scheme also requires control of the renderer, so it suits services that export videos rather than videos already in circulation. \Cref{app:scope} discusses the scope of the evaluation, an adapted optimization attack, and responsible use.

\bibliographystyle{plainnat}
\bibliography{refs}

\clearpage
\appendix
\addtocontents{toc}{\protect\setcounter{tocdepth}{1}}
\section{Proofs}
\label[appendix]{app:proofs}
Throughout, $\chi(t)$ denotes the square wave of one slot, equal to $+1$ on its first $w$ frames and $-1$ on its last $w$ frames, so that $\sum_t\chi(t)=0$ and $\sum_t\chi(t)^2=2w$.

\subsection{\texorpdfstring{Proof of \cref{prop:gap}}{Proof of the execution result}}
\begin{proof}
The key is fixed throughout. Let $\mu$ and $\nu$ be the laws of $\mathcal{R}(\mathcal{C}^{w})$ and $\mathcal{R}(\mathcal{C})$. The transformation and the detector together map a rendered video $x$ to a decision in $\{0,1\}$. Let $h(x)\in[0,1]$ be the probability of the decision 1 given $x$, taken over any internal randomness of $\mathcal{A}$ and $D$. The two rates are $\int h\,d\mu$ and $\int h\,d\nu$, and
\[
\Bigl|\int h\,d\mu-\int h\,d\nu\Bigr|\le\sup_{0\le h\le1}\Bigl|\int h\,d(\mu-\nu)\Bigr|=\TV(\mu,\nu)=\eta .
\]
If marking leaves the frames unchanged, then $\mathcal{R}(\mathcal{C}^{w})=\mathcal{R}(\mathcal{C})$ for the paired programs, the two laws coincide, and $\eta=0$.
\end{proof}

\subsection{\texorpdfstring{Proof of \cref{thm:contrast}}{Proof of the contrast theorem}}
\begin{proof}
Without clipping and on opaque paint, \cref{eq:render} gives $r_t(p)=q(p)\,d_t$, where $q(p)$ is $+1$ on group $A$, $-1$ on group $B$, and $0$ elsewhere. Averaging over the frame gives $(a_t-b_t)d_t$, which is item 1. For item 2, $\mu_A(r_t+h_t)=d_t+h_t$ and $\mu_B(r_t+h_t)=-d_t+h_t$, and the difference is $2d_t$. Item 3 holds because $q$, and therefore $r_t$, is constant on the visible interior of each object. For item 4, $\norm{r_t(p)}^2=q(p)^2\norm{d_t}^2$, whose average over pixels and the three channels is $(a_t+b_t)\norm{d_t}^2/3$. Adding $d_t$ to the whole frame gives $\norm{d_t}^2/3$. At constant coverage, the ratio of the two mean squared errors is $a+b$ in every frame, and PSNR changes by $-10\log_{10}(a+b)$.
\end{proof}

\subsection{\texorpdfstring{Proof of \cref{thm:survival}}{Proof of the survival theorem}}
\begin{proof}
\emph{Item 1.} Insert the decomposition of \cref{ass:fidelity} into $\rho$. The watermark terms contribute $\frac{1}{4w_a}\sum_t\chi(t)^2\,2\beta_a s=\beta_a s$. For the content of one group, write the slot frames as $t_1,\dots,t_{2w_a}$ and pair frame $t_k$ with $t_{k+w_a}$:
\[
\Bigl|\sum_t\chi(t)m_g(t)\Bigr|=\Bigl|\sum_{k=1}^{w_a}\bigl[m_g(t_k)-m_g(t_{k+w_a})\bigr]\Bigr|\le w_a\cdot w_a\lambda_a .
\]
The two groups together contribute at most $2w_a^2\lambda_a/(4w_a)=\frac12w_a\lambda_a$. The distortion terms contribute at most $\frac{1}{4w_a}\cdot2w_a\cdot2\varepsilon_a=\varepsilon_a$. This proves the bound, and the sign of $\rho$ equals $s$ whenever the bound is smaller than $\beta_a$.

\emph{Item 2.} The keyed permutation and sign mask map the code to an equivalent code and preserve Hamming distance. Two codewords differ in at least $d_{\min}=10$ positions, so a word with at most $\lfloor(d_{\min}-1)/2\rfloor=4$ wrong signs is closer to the transmitted codeword than to any other.

\emph{Item 3.} Let $c\in\{-1,+1\}^{64}$ be the transmitted codeword, let $c'\ne c$ be another one at Hamming distance $h\ge d_{\min}$, and let $y=c+e$. Then $\norm{c-c'}_2=2\sqrt h$ and
\[
\norm{y-c'}^2-\norm{y-c}^2=\norm{c-c'}^2+2\langle e,c-c'\rangle\ge4h-4\sqrt h\,\norm{e}_2=4\sqrt h\,\bigl(\sqrt h-\norm{e}_2\bigr),
\]
which is positive when $\norm{e}_2<\sqrt{d_{\min}}\le\sqrt h$. The transmitted codeword is therefore the unique nearest one.
\end{proof}
The released decoder weights each axis by an estimate of its reliability. Items 2 and 3 concern the unweighted nearest-codeword decoder, for which the statement is clean.

\subsection{\texorpdfstring{Proof of \cref{prop:filter}}{Proof of the filter proposition}}
\begin{proof}
With $\chi_j(t)=\chi(t-2wj)$, the trace is $x(t)=\beta\sum_j s_j\chi_j(t)$. Dividing by $\beta$, filtering, and correlating with $\chi_j/(2w)$ gives
\[
\frac{1}{2w}\sum_t\chi_j(t)\,\frac1\ell\sum_{|\tau|\le(\ell-1)/2}\sum_i s_i\,\chi_i(t+\tau)=\sum_i s_i\,\frac{1}{2w\,\ell}\sum_{|\tau|\le(\ell-1)/2}\kappa_w\bigl(2w(j-i)+\tau\bigr),
\]
where $\kappa_w(\tau)=\sum_t\chi(t)\chi(t+\tau)$ is the autocorrelation of the square wave. Counting overlapping frames gives $2w-3|\tau|$ for $|\tau|\le w$, $|\tau|-2w$ for $w\le|\tau|\le2w$, and $0$ beyond. Since $(\ell-1)/2\le2w$, only $i\in\{j-1,j,j+1\}$ contribute, and $\kappa_w$ is even, so the two neighbor gains are equal. The value $s_j\rho_j/\beta$ is smallest when both neighbors take the unfavorable sign, where it equals $g_0-2|g_1|$. The sign survives for all neighbors if and only if this is positive. Filtering and correlation are linear, so further terms in the trace add their own contribution.
\end{proof}
The accuracy without noise in \cref{tab:filter} follows by enumerating the four sign patterns of the two neighbors and counting a zero statistic as one half. The same proposition covers global mode under a frame-global filter, because there the frame mean carries the whole signal. In the benchmark, offsets are rounded to integers, backdrops may clip, local smoothing skips pixels where a neighbor frame differs from the center by more than 6 code values, and every clip is compressed afterwards. Measured values are therefore not expected to match exactly.

\subsection{\texorpdfstring{Proof of \cref{thm:heldout}}{Proof of the held-out theorem}}
\begin{proof}
Write $\SX=\frac12(T_1+T_2)$ with
\[
T_i=\frac{u_i(\theta_i)^\top H\,u_{3-i}(\theta_i)}{\sqrt E\,\sqrt{\norm{w_i}^2+0.12\,E}} .
\]
The matrix $H$ and the scale $E$ depend only on the video. Condition on the relation vector, which fixes the folds.

\emph{Item 1.} The angle $\theta_i$ and the pattern $w_i$ depend only on the signs of fold $i$. Flip all free signs of fold $3-i$. For chrominance, this flips the $C_b$ sign and, through the fixed relation, the $C_r$ sign of each pair, so $u_{3-i}(\theta)$ changes sign for every $\theta$. The flip preserves the law of the signs and maps $T_i$ to $-T_i$. Since $T_i$ is bounded, $\E[T_i]=0$ for $i=1,2$, although $T_1$ and $T_2$ are dependent.

\emph{Item 2.} Let $\sigma$ collect the free signs of fold $3-i$, so that $u_{3-i}(\theta)=M_\theta\sigma$. For luminance, $M_\theta$ selects coordinates and $M_\theta^\top M_\theta=I$. For chrominance, sign $\sigma_j$ with relation $r_j\in\{-1,+1\}$ enters two coordinates with coefficients $\cos\theta-r_j\sin\theta$ and $r_j\cos\theta+\sin\theta$, whose squares sum to 2, so $M_\theta^\top M_\theta=2I$. Hence $M_\theta^\top M_\theta=\nu_XI$. Given fold $i$, $T_i=\langle z_i,\sigma\rangle$ with
\[
\norm{z_i}=\frac{\norm{M_{\theta_i}^\top Xw_i}}{\sqrt E\sqrt{\norm{w_i}^2+0.12E}}\le\frac{\sqrt{\nu_X}\,\norm{X}_{\mathrm{op}}\norm{w_i}}{\sqrt E\,\norm{w_i}}=\sqrt{\frac{\nu_X\lambda_{\max}(H)}{E}}
\]
when $w_i\ne0$, and $z_i=0$ otherwise. By Hoeffding's lemma, $\E[e^{sT_i}]\le\exp\bigl(s^2\nu_X\lambda_{\max}(H)/(2E)\bigr)$ for all $s$. The Cauchy--Schwarz inequality gives $\E[e^{s\SX}]\le\sqrt{\E[e^{sT_1}]\,\E[e^{sT_2}]}$, which obeys the same bound. The Chernoff bound with $s=\tau E/(\nu_X\lambda_{\max}(H))$ yields the claim.

\emph{Item 3.} The modified numerator is $u_i(\theta_i)^\top XX^\top u_i(\theta_i)=\norm{w_i}^2\ge0$. The score is a sum of nonnegative terms and vanishes only when $w_1=w_2=0$. If this does not happen for every key, some key with positive probability gives a positive score, and the mean is positive.

\emph{Item 4.} A permutation of regions replaces $X$ by $X\Pi$ for a permutation matrix $\Pi$. This and the replacement of $X$ by $-X$ leave $H=XX^\top$ unchanged at every phase, and the score depends on the video only through these matrices.
\end{proof}

\subsection{\texorpdfstring{Proof of \cref{thm:rank}}{Proof of the rank theorem}}
\begin{proof}
\emph{Item 1.} Fix a length and a branch, and condition on the video. The test key and the $N_b$ bank keys are exchangeable, so the rank of the test score among all $N_b+1$ scores, with ties counted against it, satisfies $\Pp[p_b\le k/(N_b+1)]\le k/(N_b+1)$ for every integer $k$. Hence $\Pp[p_b\le\alpha]\le\alpha$ for every $\alpha$. A union bound over the two branches gives $\Pp[2\min(p_G,p_O)\le\alpha]\le\alpha$, and a union bound over the $L$ lengths in $\mathcal{L}$ gives the second statement. The search may choose the lengths it evaluates depending on the key, because they all belong to $\mathcal{L}$. Independence between branches or lengths is not needed.

\emph{Item 2.} By \cref{eq:fusion}, $p_O\ge1/(N_O+1)$. If the object branch attains the best result, then $p_{\mathrm{uni}}=\min(1,2p_O)\ge2/(N_O+1)$, and $Z=-\Phi^{-1}(p_{\mathrm{uni}})\le\bar Z(N_O)$ because $\Phi^{-1}$ is increasing.

\emph{Item 3.} The event $Z\ge\bar Z(N_O)$ requires $\min(p_G,p_O)\le1/(N_O+1)$ at some length. By item 1 and a union bound over two branches and $L$ lengths, its probability is at most $2L/(N_O+1)$. This is at most $\alpha$ exactly when $N_O\ge2L/\alpha-1$.
\end{proof}

\subsection{Numerical Checks}
We checked each statement numerically. The minimum distance was computed by an exact search over all 64 start states of the tail-biting trellis. The filter gains were recomputed from sampled square waves in rational arithmetic. For item 1 of \cref{thm:heldout}, we enumerated all $2^{12}$ sign patterns on random pilot matrices with 1, 3, and 40 regions, for luminance and chrominance, and obtained means below $10^{-15}$ in absolute value; the tail bound of item 2 held on a grid of 300 thresholds. For \cref{thm:survival}, 40{,}000 random and adversarial slots never exceeded the bound of item 1, and the worst case attained it.

\section{Implementation Details}
\label[appendix]{app:implementation}

\cref{tab:notation} collects the notation. The rest of this section gives the settings needed to reproduce the marked renderer and the detector. No setting of \rmark{} is tuned per scene.

\begin{table}[h]
  \centering
  \caption{\textbf{Notation.}}
  \label{tab:notation}
  \small\setlength{\tabcolsep}{8pt}
  \begin{tabular}{ll}
  \toprule
  \head Symbol & Meaning \\
  \midrule
  $\mathcal{C},\;K,\;m$ & program, secret key, 32-bit identifier of the export \\
  $V_t,\;V^{w}_t$ & clean and marked frame at time $t$ \\
  $P=160$ & packet length in frames \\
  $w_a,\;\beta_a$ & chip width in frames and amplitude in code values on axis $a\in\{Y,C_b,C_r\}$ \\
  $s_{a,j}$ & symbol in slot $j$ of axis $a$, with value $-1$ or $+1$ \\
  $d_t$ & keyed RGB offset at frame $t$ \\
  $q_o$ & group sign of object $o$: $+1$ for group $A$, $-1$ for group $B$, $0$ if unmarked \\
  $a_t,\;b_t$ & fractions of frame $t$ covered by groups $A$ and $B$ \\
  $\varepsilon_a,\;\lambda_a$ & bounds on region-mean distortion and on content drift per frame \\
  $X\in\R^{n\times R},\;H=XX^\top$ & demodulated pilot matrix over $R$ regions and its Gram matrix \\
  $S_Y,\;S_C$ & held-out pilot scores of luminance and chrominance \\
  $N_G,\;N_O$ & sizes of the null banks of the global branch $G$ and the object branch $O$ \\
  $v,\;L$ & playback speed and number of candidate lengths in the speed search \\
  \bottomrule
  \end{tabular}
\end{table}

\subsection{Marked Renderer}
\para{Paint edits.} For HTML and SVG, a script injected into the page collects visible elements at every frame, reads the computed \texttt{fill}, \texttt{stroke}, and \texttt{background-color}, adds $q_od_t$ to each channel, and restores the original values before the next frame. For Manim, the same edit is applied to the paint of each vector object just before it is rasterized. Both renderers change only paints with a luma of at least 65. The HTML script also requires a solid paint, an effective opacity of at least 0.025, and a painted area of at least two pixels. Elements whose box covers 55\% of the frame or more are treated as backdrops, and strips that run from edge to edge are left alone as well.

\para{Object groups.} The painted area of an element is estimated from its box clipped to the frame, its shape, its stroke width, and its opacity. In each frame, new elements are sorted by area, and each joins the group with the smaller current total. Group membership never changes afterwards, so an object does not flip its sign when others appear or disappear.

\para{Router.} The two probe frames are $0$ and $\lfloor T/2\rfloor$ for a clip of $T$ frames. At each probe, the renderer paints one group at a time in strongly altered colors and counts the pixels that change by at least 8 code values. This measures visible paint and accounts for occlusion. Pixels that respond to both groups count one half for each.

\para{Global mode.} The offset $d_t$ is added to every pixel. The amplitude $\beta_Y$ depends on the mean luma of the first frame. It is 0.50 up to luma 64, 1.00 from luma 128, and linear in between, while $\beta_C$ stays at 0.65. The animation clock advances by $1+0.22\,c_t$ nominal frames per frame, where $c_t=\pm1$ follows 40 additional pilot symbols of 4 frames each. Every complete symbol sums to zero, so the clock never deviates by more than 0.44 frames. The number of rendered frames does not change.

\subsection{Blind Detector}
\cref{tab:constants} lists the constants of both branches. None of the steps before the pilot correlation uses the key.

\begin{table}[h]
  \centering
  \caption{\textbf{Detector settings at 720p and 30 frames per second.} Colors are in code values. Tolerances apply to every RGB channel.}
  \label{tab:constants}
  \small\setlength{\tabcolsep}{7pt}
  \begin{tabular}{lll}
  \toprule
  \head Step & Global branch & Object branch \\
  \midrule
  Sampling of rows and columns & every 2nd & every 4th \\
  Difference to the four neighbors & at most 2 & at most 3 \\
  Range within 9 frames & at most 12 & at most 12 \\
  Margin to clipping & $[3,252]$ if 100 samples remain & $[3,252]$ \\
  Color bins & none & $\min(\lfloor c/44\rfloor,5)$ per channel \\
  Minimum support & 100 samples per frame & 3 samples in $\max(5,\lceil0.15T\rceil)$ frames \\
  Spatial average & after clamping 5\% at each end & weight $\min(n/6,1)$ for $n$ samples \\
  Observed slot & total support above 0.25 & total weight at least 1.5 \\
  Phase refinement & within 2 frames of the peak & none \\
  Null draws, fixed speed & 32{,}768 & 4{,}095 \\
  \bottomrule
  \end{tabular}
\end{table}

\para{Global branch.} Each kept pixel is compared with its own mean over 9 frames, and the difference is converted to $Y$, $C_b$, and $C_r$ and averaged over the frame. On frames where almost every flat pixel is close to black or white, the clipping rule is dropped so that some signal remains. The three traces are folded modulo 160 frames for every phase and correlated with the color pilots and, where edges move, with the clock pilots. Among the phases within 2 frames of the peak and within 0.35 of its score, the detector then picks the one with the largest sum of pilot correlations, where each channel is divided by its largest pilot norm over all phases. A rotation between $C_b$ and $C_r$ is fitted from at least six observed pilot pairs and undone, unless the fit is poor.

\para{Object branch.} The mean over 9 frames is again subtracted from every pixel before pixels are grouped by tile and color. The value of a slot is scaled by $\sqrt{\min(n/(2w_a),1)}$, where $n$ is its total weight, divided by the root mean square of its region with a floor of 0.12, and centered across regions. The folds are fixed as follows. Luminance pilots alternate between the two folds. Chrominance pilots with equal signs on $C_b$ and $C_r$ alternate, and so do those with opposite signs, so each fold holds three pairs of each kind.

\para{Phase score.} The object branch adds $0.20\,\min(1,r/0.30)\,S_{\mathrm{mot}}$ to $S_Y+S_C$, where $S_{\mathrm{mot}}$ is the correlation of edge motion with the clock pilots and $r$ is the fraction of frame pairs with measurable motion.

\para{Soft values.} In the object branch, a slot is erased if the visible regions carry at most 2\% of the total weight of either sign. An axis is erased if fewer than three of its pilots are visible or if its estimated gain $g$ is not positive. Otherwise its values are multiplied by $2g/\max\bigl(\hat\sigma^2,(0.25g)^2,0.015^2\bigr)$, where $\hat\sigma^2$ is the mean squared pilot error. In the global branch, let $r_j$ be the summed contrast of pilot slot $j$, $n_j$ its support, and $u_j$ its sign. With $g=\sum_jr_ju_j/\sum_jn_j$ and $\hat\sigma^2$ the mean of $(r_j-g\,n_ju_j)^2/n_j$, the summed contrasts of the axis are multiplied by $g/\max\bigl(\hat\sigma^2,(0.15\max(g,0.1))^2\bigr)$. The same two rules erase an axis.

\para{Null banks and ties.} Each null draw repeats the full search over 160 phases on the features of the tested video. The payload comes from the branch with the smaller $p_b$, and from the global branch if both are equal. Before ranking, the best score over phases is rounded to 6 decimals in the object branch and to 12 in the global branch. To keep $Z$ finite, $p_{\mathrm{uni}}$ is capped at one minus its smallest possible value. The final score is rounded to 12 decimals and must strictly exceed the cutoff, so ties are rejected.

\subsection{Speed Search}
Suppose that $M$ frames are observed. For a candidate speed $v$, the detector sets $n=\mathrm{round}(Mv)$ and reads the trace at
\begin{equation*}
  t_i=\min\Bigl(M-1,\;\Bigl\lfloor\frac{2iM+n}{2n}\Bigr\rfloor\Bigr),\qquad i=0,\dots,n-1,
\end{equation*}
which is the nearest observed frame for each source frame. The first pass covers $v\in[0.900,1.120]$ in steps of 0.005, and the second pass refines the two best lengths in steps of 0.001. Several speeds can give the same length $n$, and each length is scored once. The possible lengths are the integers between $\mathrm{round}(0.9M)$ and $\mathrm{round}(1.12M)$, which is the set $\mathcal{L}$ in \cref{thm:rank}. Its size is 45 for $M=200$, the longest clips at $1.05\times$, and at most 50 in our experiments. Region extraction runs only once per clip, because all candidates share the same traces. \rmark+Sync uses 32{,}768 draws in both branches.

\section{Evaluation Protocol}
\label[appendix]{app:protocol}

\subsection{Scenes}
\cref{tab:scenes} lists the benchmark. The HTML scenes are shots of ten VibeVideoBench stories~\citep{diao2026vibevideobench}. The Manim scenes run 7 seconds at 30 frames per second.

\begin{table}[h]
  \centering
  \caption{\textbf{Benchmark scenes and router decisions.}}
  \label{tab:scenes}
  \small\setlength{\tabcolsep}{9pt}
  \begin{tabular}{llccc}
  \toprule
  \head Source & Style & Scenes & Object mode & Global mode \\
  \midrule
  HTML/SVG/JS & Dark & 4 & 3 & 1 \\
   & Bright, flat & 5 & 5 & 0 \\
   & Warm, complex & 5 & 5 & 0 \\
   & Short clips & 2 & 1 & 1 \\
  \midrule
  Manim & Pure black & 3 & 2 & 1 \\
   & Dark studio & 4 & 0 & 4 \\
   & Light & 4 & 2 & 2 \\
   & Rich motion & 3 & 0 & 3 \\
  \midrule
  Total &  & 30 & 18 & 12 \\
  \bottomrule
  \end{tabular}
\end{table}

\subsection{Self-Made Scenes}
\label[appendix]{app:selfmade}
\para{Videos.} The ten scenes of \cref{fig:gallery} last 10.67 seconds at 30 frames per second. Blender scenes are rendered with EEVEE, and Three.js scenes run in WebGL. \rmark{} uses global mode for nine scenes and object mode for the Manim scene. Each video carries a 32-bit identifier and is scored with its true key and five wrong keys. PSNR is measured against a render with the same clock, so it reflects only the color change.

\begin{figure}[h]
  \centering
  \includegraphics[width=\linewidth]{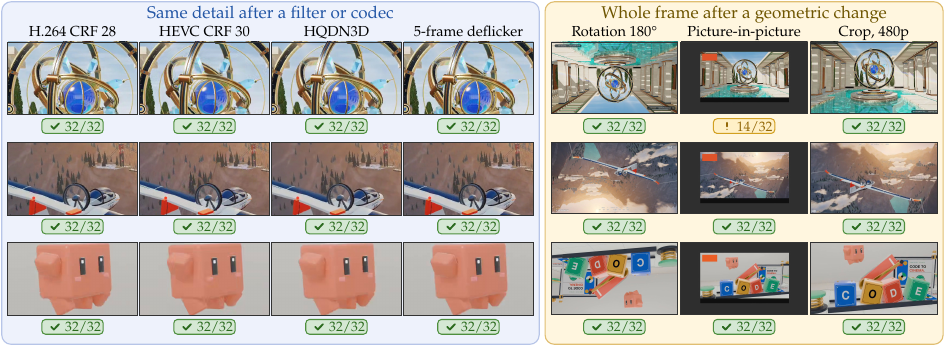}
  \caption{\textbf{Transformed frames of three self-made scenes.} From top to bottom: Solaris Pavilion, Aerovane, and Letter Atelier. The left part shows the same detail of $480\times270$ pixels at 1080p, and the right part shows whole frames. Labels give the correct bits. All clips pass the cutoff, and the yellow label marks the one whose identifier is wrong.}
  \label{fig:selfattack}
\end{figure}

\para{Transformations.} The published export is encoded in H.264 at CRF 17. The other seven conditions are H.264 at CRF 28, HEVC at CRF 30, HQDN3D, a de-flicker filter, a 180-degree rotation, the picture-in-picture layout, and a crop scaled to 480p. Their settings follow \cref{tab:attacks}, except for de-flickering. That filter works over five frames here, and its results should not be compared with the nine-frame filter of \cref{tab:redis}. In a control on 320 frames of the released demo scene in global mode, the five-frame filter of FFmpeg leaves all 32 bits correct, whereas the nine-frame filter leaves 12. \cref{fig:selfattack} shows frames of three scenes.

\para{Visual comparison.} \cref{fig:purity} uses lossless frames at 1280$\times$720. The Manim, Three.js, and Blender frames come from Spectral Flow, Solaris Pavilion, and Lumina Prism. The HTML/SVG page is an additional specimen that is not included in \cref{tab:selfmade}. On these single frames, FlatVar (using the $19\times19$ constant-color criterion of \cref{app:quality}) is defined on the page and on Spectral Flow, where it is zero for \rmark{} and between 0.0203 and 0.163 for the three post-hoc methods. The other two frames contain no region of constant color, so we report DiffVar for all four. We added DiffVar for this reason once the other measurements were available, so it was not fixed in advance. As on the benchmark, \rmark{} changes the backdrop more over time than the post-hoc methods. BG dtLab lies between 0.072 and 0.871 for \rmark{} on these four clips and is at most 0.009 for the others.

\subsection{Payload Matching}
Every method embeds the same 32 bits into a given scene. \rmark{} and \rmg{} encode them into 64 symbols. VideoSeal and PixelSeal have 256-bit payloads, so each bit is repeated 8 times under a keyed permutation and mask, and the raw outputs of the detector are summed over the copies. The detection score measures how well the copies agree and does not use the true identifier. TrustMark-Q repeats each bit 3 times. RivaGAN and DWT-DCT-SVD carry 32 bits without redundancy, so agreement cannot be measured. Their detection score compares the soft output with the registered identifier, which gives them an advantage in detection but not in exact recovery.

\para{Amplitudes of \rmg.} The marked videos of \rmg{} were frozen before the luminance rule of \cref{sec:routing} reached its final form. On 26 of the 30 scenes, their amplitudes equal the rule. On three dark HTML scenes they are $(\beta_Y,\beta_C)=(0.80,0.44)$ instead of $(0.50,0.65)$, and on one short clip they are $(0.96,0.61)$ instead of $(0.91,0.65)$. The ablation in \cref{tab:ablation} uses the final rule in all cells.

\subsection{Cutoffs and False Positives}

\begin{table}[h]
  \centering
  \caption{\textbf{Frozen cutoffs and false positives.} The calibration set of \rmark, \rmg, VideoSeal, and PixelSeal has 30 scenes, 7 redistribution conditions, and 100 wrong keys. The other three methods were calibrated on six scenes with 500 wrong keys per scene and the 11 stress attacks. The stress test column uses fresh wrong keys on the other 24 scenes. Cutoffs are printed with four decimals, and the counts use their full precision.}
  \label{tab:cutoffs}
  \small\setlength{\tabcolsep}{6.5pt}
\begin{tabular}{lcccc}
\toprule
\head & & \multicolumn{2}{c}{Wrong keys above the cutoff} & Clean videos \\
\head Method & Cutoff & Calibration set & Stress test & above the cutoff \\
\midrule
\ours RenderMark & 2.2662 & 208 / 21{,}000 (0.99\%) & 317 / 26{,}400 (1.20\%) & 0 / 30 \\
RM-Global & 2.3059 & 210 / 21{,}000 (1.00\%) & 289 / 26{,}400 (1.09\%) & 0 / 30 \\
TrustMark-Q & 0.2437 & 330 / 33{,}000 (1.00\%) & 306 / 26{,}400 (1.16\%) & 0 / 30 \\
PixelSeal & 0.0868 & 210 / 21{,}000 (1.00\%) & 304 / 26{,}400 (1.15\%) & 0 / 30 \\
VideoSeal & 0.0915 & 210 / 21{,}000 (1.00\%) & 190 / 26{,}400 (0.72\%) & 0 / 30 \\
DWT-DCT-SVD & 0.4084 & 330 / 33{,}000 (1.00\%) & 242 / 26{,}400 (0.92\%) & 0 / 30 \\
RivaGAN & 0.3918 & 330 / 33{,}000 (1.00\%) & 256 / 26{,}400 (0.97\%) & 1 / 30 \\
\bottomrule
\end{tabular}

\end{table}

Each cutoff is the 99th percentile of the pooled wrong-key scores, taken as an order statistic. It is an empirical value and not a guarantee for new content. \cref{tab:cutoffs} lists the values. With fresh keys and attacks, the rate of \rmark{} is 1.20\%, and those of the other methods lie between 0.72\% and 1.16\%. Because \rmark, \rmg, VideoSeal, and PixelSeal are calibrated on the scenes they are later tested on, we checked this choice in three ways.

\para{Leaving out stories.} We grouped the scenes into 24 stories, refitted the cutoff without one story at a time, and tested on the story left out. The wrong-key rate of \rmark{} on held-out stories is 208 of 21{,}000, or 0.99\%, and it lies between 0.99\% and 1.01\% for the other three methods. The number of verified clips stays the same for all four methods under all seven conditions.

\para{Ablation.} The ablation in \cref{tab:ablation} has its own cutoff of 2.2642, fixed on 12{,}800 wrong-key scores pooled over its four cells and four conditions. Local smoothing is the fourth condition and is not shown in the table.

\para{Transfer between engines.} A cutoff fitted on HTML scenes gives \rmark{} a wrong-key rate of 1.08\% on Manim scenes, and a cutoff fitted on Manim scenes gives 0.94\% on HTML scenes. No clean video exceeds either cutoff under its true key.

\para{More clean videos.} We scored 269 clean clips with a fixed key: 115 original VibeVideoBench videos, 14 Manim masters, and 140 attacked copies of the Manim masters. The largest score of \rmark{} is 2.317. Two clips, or 0.7\%, exceed the cutoff of 2.266, in line with the nominal rate of 1\%.

\subsection{Transformations}
\label[appendix]{app:attacks}

\begin{table}[h]
  \centering
  \caption{\textbf{Transformations.}}
  \label{tab:attacks}
  \small\setlength{\tabcolsep}{6pt}
  \begin{tabularx}{\linewidth}{lX}
  \toprule
  \head Name & Setting \\
  \midrule
  Crop, 480p & central crop of 90\% per side, scaled to a height of 480 \\
  Color & brightness $+0.03$, contrast $\times1.06$, saturation $\times1.12$ \\
  Global deflicker & the rounded difference between the 9-frame mean and the current mean of each RGB channel, added to every pixel and clipped \\
  Local smoothing & rounded 5-frame mean at pixels where every channel of the four neighbor frames is within 6 code values of the center, other pixels unchanged \\
  Speed & time stamps divided by the speed, then resampled to 30 frames per second \\
  \midrule
  SD-VAE & encoding and decoding with \texttt{sd-vae-ft-mse}, posterior mode \\
  SD-VAE + noise & the same with Gaussian noise of standard deviation 0.10 on the unscaled latent \\
  CompressAI Q3 & factorized-prior model \texttt{bmshj2018}, quality 3 \\
  Real-ESRGAN & reduction to $640\times360$, $\times4$ anime model, reduction to $1280\times720$ \\
  Spectral & damping of high spatial frequencies by up to 45\%, bilateral filter, largest of five strengths with AlexNet LPIPS at most 0.02 \\
  BM3D & FFmpeg filter with $\sigma=10$ and block size 8 \\
  HQDN3D & spatial strengths 10 and 8, temporal strengths $10^{-6}$ \\
  Rotation 180$^\circ$ & both axes flipped, without correction before detection \\
  Picture-in-picture & scaled to $896\times504$ on a $1280\times720$ canvas with two opaque boxes \\
  HEVC CRF 30 & x265, preset \texttt{fast} \\
  \bottomrule
  \end{tabularx}
\end{table}

\cref{tab:attacks} gives the settings. Both temporal filters repeat the first and last frame at the ends of the clip. Except for HEVC, every clip is encoded with H.264 at CRF 28 and 4:2:0 chroma after the transformation. The spectral attack is our own surrogate for detector-free removal and is not the published UnMarker attack~\citep{kassis2025unmarker}, which \cref{app:unmarker} examines in an adapted form.

H.264 at CRF 28 appears both in \cref{tab:redis} and in \cref{fig:stress}. The two runs used different FFmpeg builds and machines, and the counts of verified clips differ by one for VideoSeal, 19 and 20. On six scenes for which the stress test was run on both platforms, 446 of 462 verification decisions agree when the whole pipeline is repeated, and 454 of 462 agree when the same attacked files are scored.

The stress test and the speed searches at unseen speeds ran on one machine with an RTX 4090 D. The attacks with neural networks, the neural detectors, and the speed search used the GPU, and the detectors of \rmark, \rmg, and DWT-DCT-SVD ran on the CPU. The rendering times in \cref{tab:stress,tab:latency} were measured on an Apple M4.

\needspace{9\baselineskip}
\section{Additional Results}
\label[appendix]{app:results}
This section compares the distortion law with measurements, adds quality metrics, and breaks the detection results down by attack, color axis, and speed.

\subsection{Distortion Law}
\label[appendix]{app:distortion}

\begin{table}[h]
  \centering
  \caption{\textbf{Distortion law on the eight ablation scenes.} The column ``Law, no clipping'' is the PSNR of adding the rounded offset to every pixel without clipping. Coverage is the mean of the two router probes. The gain is the PSNR of object mode minus that of global mode, predicted by item 4 of \cref{thm:contrast} and measured.}
  \label{tab:distortion}
  \small\setlength{\tabcolsep}{7pt}
\begin{tabular}{lcccccc}
\toprule
\head & Coverage & \multicolumn{2}{c}{Global mode, PSNR} & Object mode, & \multicolumn{2}{c}{Gain (dB)} \\
\head Scene & $a+b$ & Law, no clipping & Measured & measured & Item 4 & Measured \\
\midrule
HTML, dark (1) & 0.273 & 47.46 & 47.48 & 51.13 & 5.63 & 3.65 \\
HTML, dark (2) & 0.221 & 47.46 & 47.47 & 54.35 & 6.55 & 6.88 \\
HTML, light & 0.231 & 45.50 & 46.17 & 50.74 & 6.37 & 4.57 \\
HTML, warm & 0.170 & 45.50 & 45.60 & 53.54 & 7.70 & 7.94 \\
Manim, black (1) & 0.116 & 47.46 & 50.01 & 57.52 & 9.35 & 7.51 \\
Manim, black (2) & 0.120 & 47.46 & 50.09 & 55.52 & 9.19 & 5.43 \\
Manim, white (1) & 0.092 & 45.50 & 48.18 & 55.38 & 10.34 & 7.20 \\
Manim, white (2) & 0.113 & 45.50 & 48.02 & 54.27 & 9.47 & 6.25 \\
\midrule
Mean &  &  & 47.88 & 54.06 & 8.07 & 6.18 \\
\bottomrule
\end{tabular}

\end{table}

\cref{tab:distortion} compares \cref{thm:contrast} with measured PSNR on the scenes of \cref{tab:ablation}. For the frame-wide offset, the law averages the squared rounded RGB offset over the eight combinations of symbol signs. It predicts 47.46 dB for a frame-wide offset with $\beta_Y=0.50$ and 45.50 dB with $\beta_Y=1.00$. On the two dark HTML scenes and the warm scene, whose colors rarely clip, the measured values are within 0.1 dB of the law. On the light scene the measured value is 0.67 dB higher. On black and white backdrops they are higher by 2.5 to 2.7 dB, because clipping removes one half of the pattern.

The gain of object mode follows the same reasoning. Item 4 assumes equal amplitudes and no clipping. The predicted gain averages 8.07 dB, and the measured gain averages 6.18 dB. Several effects contribute to the gap. Global mode uses the lower luminance amplitude on dark scenes, which raises its PSNR, and it benefits from clipping on black and white backdrops. Coverage also varies over a clip, while the law uses two probe frames. The law is therefore a reference for the size of the gain and not an exact forecast.

\subsection{Further Quality Metrics}
\label[appendix]{app:quality}
\para{Definitions.} FlatVar uses 16 evenly spaced frames of a clip and averages those that contain eligible pixels. A variance of $10^{-8}$ is subtracted at each pixel to remove rounding errors, and negative values are set to zero. BG dtLab and the backdrop comparison in \cref{sec:purity} use a mask of still, flat backdrop pixels that is defined on the clean video. Three scenes have no such pixels, and there the mask consists of the most stable pixels near the frame edge.

\begin{table}[h]
  \centering
  \caption{\textbf{Further quality metrics.} Mean absolute change is in RGB code values. LPIPS uses AlexNet features. tLP is the mean absolute difference between marked and clean video in the LPIPS distance of adjacent frames, over 30 frame pairs. Flicker is the normalized change between adjacent frames on pixels that are still in the clean video, which exist in 28 scenes. All other columns average 30 scenes.}
  \label{tab:extra}
  \small\setlength{\tabcolsep}{9pt}
\begin{tabular}{lcccc}
\toprule
\head Method & Mean abs. change~\down & LPIPS $\times10^3$~\down & tLP $\times10^3$~\down & Flicker $\times10^3$~\down \\
\midrule
\ours RenderMark & 0.544 & 1.06 & 1.22 & 1.476 \\
RM-Global & 1.116 & 1.62 & 2.28 & 2.852 \\
VideoSeal & \best{0.250} & \best{0.50} & \best{0.06} & \best{0.011} \\
PixelSeal & 0.455 & 1.20 & 0.08 & 0.014 \\
\bottomrule
\end{tabular}

\end{table}

\begin{figure}[t]
  \centering
  \includegraphics[width=\linewidth]{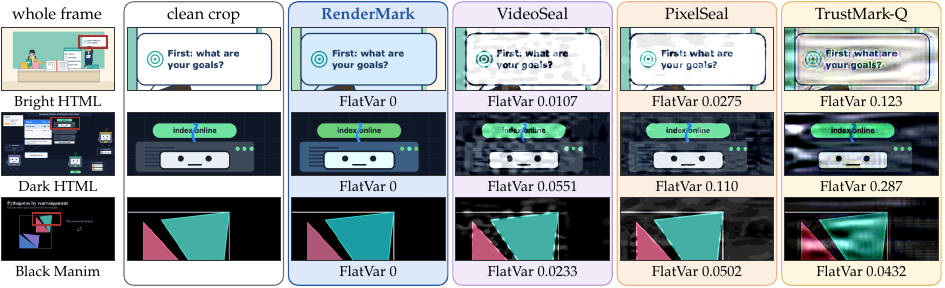}
  \caption{\textbf{Three benchmark scenes under amplification.} The color change of each method is multiplied by 20 and added back to a crop of the clean frame, as in \cref{fig:purity}. All three scenes use object mode. FlatVar is given for the whole clip.}
  \label{fig:puritybench}
\end{figure}

\cref{fig:puritybench} repeats the comparison of \cref{fig:purity} on three benchmark scenes. \cref{tab:extra} adds metrics that respond to change over time. \rmark{} improves on \rmg{} in every column. VideoSeal and PixelSeal are lower on the two temporal metrics by one to two orders of magnitude. This is expected, since our carrier has to change over time. Whether a viewer notices the change is a separate question, which \cref{app:scope} discusses.

\subsection{Detection Without Payload Recovery}

\begin{table}[h]
  \centering
  \caption{\textbf{Detected clips under the 11 attacks.} Number of clips out of 30 whose score exceeds the cutoff, whether or not all bits are correct. PSNR compares the attacked \rmark{} clip with its marked master on 16 frames. It is omitted for the two attacks that change the geometry.}
  \label{tab:detected}
  \footnotesize\setlength{\tabcolsep}{3.6pt}
\begin{tabular}{lcccccccc}
\toprule
\head Attack & PSNR (dB) & RenderMark & RM-Global & TrustMark-Q & PixelSeal & VideoSeal & DWT-DCT-SVD & RivaGAN \\
\midrule
H.264 CRF 28 & 38.2 & 29 & \best{30} & \best{30} & \best{30} & 29 & 28 & 28 \\
SD-VAE & 33.9 & 29 & \best{30} & \best{30} & \best{30} & 28 & 23 & 7 \\
SD-VAE + noise & 33.8 & 29 & \best{30} & \best{30} & \best{30} & 18 & 23 & 7 \\
CompressAI Q3 & 34.6 & \best{30} & \best{30} & 29 & \best{30} & 18 & 12 & 3 \\
Real-ESRGAN & 29.9 & \best{30} & \best{30} & 9 & 8 & 1 & 3 & 0 \\
Spectral & 34.9 & \best{30} & \best{30} & \best{30} & \best{30} & 29 & 28 & 25 \\
BM3D & 38.1 & 28 & 29 & \best{30} & \best{30} & 29 & 28 & 28 \\
Rotation 180$^\circ$ & n/a & 29 & \best{30} & 1 & 1 & 13 & 2 & 3 \\
HQDN3D & 37.5 & \best{30} & \best{30} & 29 & 20 & 14 & 28 & 12 \\
Picture-in-picture & n/a & 29 & 28 & 0 & \best{30} & 0 & 0 & 11 \\
HEVC CRF 30 & 38.5 & 25 & \best{30} & \best{30} & 28 & 24 & 20 & 16 \\
\midrule
Total of 330 &  & 318 & \best{327} & 248 & 267 & 203 & 195 & 140 \\
\bottomrule
\end{tabular}

\end{table}

\cref{tab:detected} lists detected clips, which need not decode exactly. \rmark{} detects 318 of 330 clips and \rmg{} 327. Many failures of \rmark{} are therefore failures of the payload and not of detection, and under HEVC 12 of 17 missing clips are still detected. For RivaGAN and DWT-DCT-SVD, the difference between detected and verified clips is large because their detection score uses the registered identifier.

\subsection{Symbol Accuracy by Axis}

\begin{table}[h]
  \centering
  \caption{\textbf{Accuracy of payload symbols by axis.} Percentage of the 8 luminance and 56 chrominance payload symbols recovered correctly before error correction, averaged over 30 scenes. Symbols without observations count one half.}
  \label{tab:axis}
  \small\setlength{\tabcolsep}{8pt}
\begin{tabular}{lcccc}
\toprule
\head & \multicolumn{2}{c}{RenderMark} & \multicolumn{2}{c}{RM-Global} \\
\head Condition & Luminance & Chrominance & Luminance & Chrominance \\
\midrule
Native master & 95.4 & 97.0 & 98.8 & 98.6 \\
H.264 CRF 28 & 97.5 & 96.6 & 98.8 & 96.1 \\
Crop, 480p, color & 91.7 & 90.9 & 96.7 & 94.8 \\
SD-VAE & 96.7 & 96.1 & 98.8 & 96.4 \\
CompressAI Q3 & 97.1 & 94.5 & 97.5 & 88.8 \\
Real-ESRGAN & 95.0 & 96.4 & 97.1 & 96.1 \\
HQDN3D & 98.8 & 97.2 & 98.8 & 96.8 \\
Picture-in-picture & 95.2 & 94.4 & 90.8 & 85.8 \\
HEVC CRF 30 & 97.5 & 74.2 & 98.8 & 81.1 \\
Global deflicker & 81.0 & 79.9 & 62.5 & 53.5 \\
Local smoothing & 85.4 & 57.0 & 90.0 & 58.5 \\
\bottomrule
\end{tabular}

\end{table}

\cref{tab:axis} gives the values behind \cref{fig:axis}(b) and adds \rmg. The pattern is the same for both variants. Low-bitrate HEVC and local smoothing affect chrominance far more than luminance. Global de-flickering affects both axes of the frame-wide carrier. The clips that \rmark{} loses under this filter all come from the 12 scenes in global mode. On the 18 object-routed scenes, the accuracy is 99.0\% for luminance and 98.2\% for chrominance. The stored records contain payloads and soft values but not the transmitted symbols. We recovered the keyed permutation and signs from clips whose 64 symbols were all received correctly, and the resulting symbols reproduce all 480 stored accuracies.

\subsection{Speed Search in Detail}

\begin{table}[h]
  \centering
  \caption{\textbf{Unseen speeds by source.} Verified clips for each group of scenes, number of clips with an exact payload, bit accuracy, and mean absolute error of the recovered speed.}
  \label{tab:unseen}
  \small\setlength{\tabcolsep}{6pt}
\begin{tabular}{llccccccc}
\toprule
\head & & \multicolumn{4}{c}{Verified} & Exact & Bit & Speed \\
\head Method & Speed & GLM (8) & Qwen (8) & Manim (14) & All (30) & payload & accuracy & error \\
\midrule
\ours RenderMark+Sync & $0.95\times$ & 7 & 8 & 13 & 28 & 28 & 96.5\% & 0.0018 \\
\ours  & $1.03\times$ & 7 & 6 & 13 & 26 & 27 & 95.4\% & 0.0035 \\
\ours  & $1.08\times$ & 6 & 5 & 12 & 23 & 27 & 95.4\% & 0.0059 \\
\midrule
RM-Global+Sync & $0.95\times$ & 6 & 8 & 13 & 27 & 27 & 95.5\% & 0.0012 \\
 & $1.03\times$ & 7 & 7 & 12 & 26 & 26 & 93.3\% & 0.0022 \\
 & $1.08\times$ & 7 & 7 & 13 & 27 & 27 & 97.7\% & 0.0032 \\
\bottomrule
\end{tabular}

\end{table}

\cref{tab:unseen} breaks the results at unseen speeds down by source. For both variants, the error of the recovered speed is smallest at $0.95\times$ and largest at $1.08\times$. At $1.08\times$, \rmark+Sync decodes 27 clips exactly but verifies 23, so four correct payloads are lost to the cutoff.

\para{Cutoffs.} The cutoffs of the search were fixed on 9{,}000 wrong-key scores from 30 scenes, three conditions, and 100 keys. They are 3.2972 for $N_O=4{,}095$, 3.4270 for $N_O=32{,}768$, and 3.4010 for \rmg+Sync, and they accept 85, 82, and 84 of these scores. When one story at a time is left out, the cutoff for $N_O=32{,}768$ does not change in any fold, and the wrong-key rate on held-out stories is 0.91\%.

\para{Runtime.} The GPU implementation evaluates the full null banks at every length it visits, and each key refines its own two best lengths. On six clips, it takes 0.76 seconds per clip against 29.6 seconds on the CPU, a factor of 39. Over all 30 clips at $1.05\times$, it averages 0.71 seconds, of which 0.04 seconds is decoding. At the unseen speeds, we also reran the CPU implementation on every clip for which the score of the true key or of any of 100 wrong keys lies within 0.03 of the cutoff. All 4{,}949 decisions, for 49 clips and 101 keys each, are identical.

\subsection{Rendering Cost}

\begin{table}[h]
  \centering
  \caption{\textbf{Total time in seconds for six scenes.} The clean render and \rmark{} are measured end to end, with two runs per scene. The other columns add separately measured embedding and file access to the clean render, without the time for loading a model.}
  \label{tab:latency}
  \small\setlength{\tabcolsep}{6pt}
\begin{tabular}{lccccccc}
\toprule
\head & & \multicolumn{2}{c}{Measured} & \multicolumn{4}{c}{Clean render plus separately measured embedding} \\
\head Scenes & Frames & Clean render & RenderMark & VideoSeal & PixelSeal & TrustMark-Q & RivaGAN \\
\midrule
HTML (3) & 525 & 22.15 & 23.91 & 40.88 & 51.45 & 54.52 & 192.49 \\
Manim (3) & 630 & 3.86 & 10.01 & 43.07 & 38.82 & 43.91 & 200.21 \\
\midrule
All (6) & 1155 & 26.01 & 33.92 & 83.94 & 90.27 & 98.42 & 392.71 \\
\bottomrule
\end{tabular}

\end{table}

\cref{tab:latency} splits the cost by engine. Embedding with \rmark{} adds 1.77 seconds to 525 HTML frames and 6.15 seconds to 630 Manim frames. Computing the color schedule itself costs less than a microsecond per frame. The rest is spent on the probe frames and on editing paints.

\section{Scope and Responsible Use}
\label[appendix]{app:scope}

\subsection{Limits of the Evaluation}
\para{Carrier.} The payload travels over 160 frames, so a clip shorter than 5.33 seconds shows only some of the symbols and relies on the code to fill in the rest. The two shortest clips in the benchmark have 102 and 90 frames. Both are verified after compression at CRF 28, although 23 and 27 of their 64 payload symbols are never observed. Smoothing stable pixels over 5 frames leaves only one clip verified, and HEVC at CRF 30 leaves 13 of 30 clips verified. One Manim scene with thin lines on pure black is routed to global mode and fails under all 11 attacks. A slower chrominance rate, or more payload on luminance, may help in the first two cases at the cost of capacity or visibility.

\para{Visibility.} One code value is a small step on bright fills but a larger relative step on dark ones. In an informal check, one author noticed the modulation mainly on uniform dark fields with luma between about 20 and 65, where one code value is 1.5\% to 5\% of the local level. Rendering with 10 bits per channel would allow a step four times smaller. We have not run a study with independent observers, and we make no claim about visibility beyond the reported metrics.

\para{Scenes.} The benchmark has 30 scenes, and 14 of them are Manim animations that we wrote ourselves. External Manim code and longer videos remain to be tested. So do edits that restyle a whole frame, such as style transfer~\citep{gao2026gscnet}, which change the region colors that carry the signal. The ten self-made scenes extend the content to 3D engines, but they are few, we designed them ourselves, and the post-hoc baselines were not attacked on them. The evaluation assumes one watermark per video and does not consider forgery by a party who has access to the marked renderer.

\subsection{An Adapted Optimization Attack}
\label[appendix]{app:unmarker}

\begin{table}[h]
  \centering
  \caption{\textbf{Adapted UnMarker on six scenes.} Verified clips before and after the attack, detected clips, and bit accuracy after the attack.}
  \label{tab:unmarker}
  \small\setlength{\tabcolsep}{8pt}
\begin{tabular}{lcccc}
\toprule
\head Method & Verified before & Verified after & Detected after & Bit accuracy \\
\midrule
\ours RenderMark & 6 / 6 & 3 / 6 & 3 / 6 & 82.3\% \\
RM-Global & 6 / 6 & 3 / 6 & 5 / 6 & 87.0\% \\
TrustMark-Q & 6 / 6 & 6 / 6 & 6 / 6 & 100.0\% \\
PixelSeal & 6 / 6 & 6 / 6 & 6 / 6 & 100.0\% \\
VideoSeal & 6 / 6 & 3 / 6 & 4 / 6 & 91.7\% \\
DWT-DCT-SVD & 5 / 6 & 2 / 6 & 3 / 6 & 72.9\% \\
RivaGAN & 2 / 6 & 0 / 6 & 5 / 6 & 79.7\% \\
\bottomrule
\end{tabular}

\end{table}

UnMarker~\citep{kassis2025unmarker} removes image watermarks by optimizing each image separately. Its published configuration did not fit our budget at 720p for whole videos. We therefore ran the official code in a reduced form, with three and two optimization steps for its two stages, a single $3\times3$ kernel, AlexNet features for the perceptual loss, and no cropping. The results describe this reduced attack and should not be read as robustness to the full one. The mean PSNR of the attacked clips is 33.8 dB.

\cref{tab:unmarker} shows that \rmark, \rmg, and VideoSeal each keep 3 of 6 clips, while PixelSeal and TrustMark-Q keep all six. Optimizing every frame independently adds color noise that varies from frame to frame, which acts directly on a carrier along time. Together with local smoothing, this marks the kind of attack to which the present design is most exposed.

\subsection{Responsible Use}
A successful check is evidence that a video was exported under a certain key and identifier. It requires the secret key, so it cannot be run by the public. Zero-knowledge detectors address this restriction for text~\citep{li2026zkbind}, and we do not offer an equivalent for video. Its strength depends on the false-positive rate, on how the key is managed, and on who can access the renderer. It says nothing about who had the idea for the content, whether the content is true, or which model wrote the code. An identifier for each export can link a public video to an account, so a service should tell its users that exports are marked, restrict access to keys, and keep the mapping from identifiers to accounts private. A test at a 1\% false-positive rate is not proof on its own, particularly when many keys are tried on the same video. Decisions with consequences for a person should require a stricter cutoff and further evidence. The benchmark contains synthetic animations and no personal data.

\end{document}